\PassOptionsToPackage{dvipsnames}{xcolor}
\documentclass[
    aps,
    prd,
    onecolumn,
    a4paper,
    10pt,
    amsmath,
    amssymb,
    eqsecnum,
    nofootinbib,
    longbibliography
]{revtex4-2}

\usepackage[T1]{fontenc}
\usepackage{lmodern}
\usepackage{microtype}

\usepackage[utf8]{inputenc}
\usepackage{xcolor}
\usepackage{soul}

\usepackage{mathtools,bm}
\usepackage{physics}
\usepackage{dsfont}
\usepackage{cancel}
\usepackage{slashed}

\usepackage{graphicx}
\usepackage{float}
\usepackage{dcolumn}
\usepackage{multirow,tabularx,array,makecell}

\usepackage{acro}
\acsetup{patch/maketitle=false}

\usepackage[colorlinks=true,linkcolor=blue,citecolor=blue,urlcolor=blue]{hyperref}
\usepackage{orcidlink}

\DeclareAcronym{EMT}{short = EMT, long = energy-momentum tensor}
\DeclareAcronym{QCD}{short = QCD, long = quantum chromodynamics}
\DeclareAcronym{QFT}{short = QFT, long = quantum field theory}
\DeclareAcronym{LF}{short = LF, long = light-front}
\DeclareAcronym{IF}{short = IF, long = instant-form}
\DeclareAcronym{OAM}{short = OAM, long = orbital angular momentum}
\DeclareAcronym{TAM}{short = TAM, long = total angular momentum}
\DeclareAcronym{POET}{short = POET, long = parity-odd energy-momentum tensor}
\DeclareAcronym{BF}{short = BF, long = Breit frame}
\DeclareAcronym{EF}{short = EF, long = elastic frame}
\DeclareAcronym{GF}{short = GF, long = generic frame}
\DeclareAcronym{IMF}{short = IMF, long = infinite momentum frame}
\DeclareAcronym{FST}{short = FST, long = field-strength tensor}
\DeclareAcronym{2D}{short = 2D, long = two-dimensional}
\DeclareAcronym{3D}{short = 3D, long = three-dimensional}
\DeclareAcronym{4D}{short = 4D, long = four-dimensional}
\DeclareAcronym{GPDs}{short = GPDs, long = generalized parton distributions}
\DeclareAcronym{PDFs}{short = PDFs, long = parton distribution functions}
\DeclareAcronym{AM}{short = AM, long = angular momentum}
\DeclareAcronym{GAT}{short = GAT, long = generalized angular momentum tensor}
\DeclareAcronym{GOT}{short = GOT, long = generalized orbital angular momentum tensor}
\DeclareAcronym{GST}{short = GST, long = generalized intrinsic spin tensor}
\DeclareAcronym{DVCS}{short = DVCS, long = deeply virtual Compton scattering}
\DeclareAcronym{YM}{short = YM, long = Yang--Mills}

\definecolor{hyPurple}{rgb}{0.5,0,1}
\definecolor{hyBrightGreen}{rgb}{0,1,0}

\newcommand{\commentcolor}[2]{{\color{#1}\ifmmode #2\else\sffamily #2\fi}}
\newcommand{\com}[1]{\commentcolor{blue}{#1}}
\newcommand{\hoyeon}[1]{\commentcolor{hyPurple}{#1}}

\setstcolor{red}
\soulregister{\cite}{7}
\soulregister{\ref}{7}
\soulregister{\eqref}{7}
\soulregister{\ac}{7}
\soulregister{\acs}{7}
\soulregister{\acl}{7}
\soulregister{\acp}{7}
\soulregister{\com}{1}
\soulregister{\hoyeon}{1}

\makeatletter
\newcommand{\hy@redcomment}[2]{{\color{red}\ifmmode #2\else\sffamily #2\fi}}

\newcommand{\hy@textsout}[1]{%
  \begingroup
  \let\commentcolor\hy@redcomment
  \setstcolor{red}%
  \color{red}\st{#1}%
  \endgroup
}

\newcommand{\hy@mathsout}[1]{\mathpalette\hy@mathsout@{#1}}
\newcommand{\hy@mathsout@}[2]{%
  \begingroup
  \setbox0=\hbox{$\m@th#1{\color{red}#2}$}%
  \dimen0=.5\ht0
  \advance\dimen0 by -.5\dp0
  \ooalign{%
    \copy0\cr
    \hidewidth\raise\dimen0\hbox{\textcolor{red}{\rule{\wd0}{0.45pt}}}\hidewidth\cr
  }%
  \endgroup
}

\@ifundefined{sout}{}{\let\sout\relax}
\DeclareRobustCommand{\sout}[1]{%
  \ifmmode
    \hy@mathsout{#1}%
  \else
    \hy@textsout{#1}%
  \fi
}
\makeatother

\newcommand{\manuscriptgraphic}[2][]{%
  \IfFileExists{#2}{%
    \includegraphics[#1]{#2}%
  }{%
    \fbox{\parbox[c][4cm][c]{0.9\linewidth}{%
      \centering Missing figure: \texttt{\detokenize{#2}}%
    }}%
  }%
}

\DeclareGraphicsExtensions{.jpg,.pdf,.png}

\begin{document}

\title{Chiral angular momentum in QCD and its spatial distribution inside the nucleon}

\author{Ho-Yeon Won\,\orcidlink{0000-0002-9719-7043}}
\email{won.ho-yeon.f5@f.mail.nagoya-u.ac.jp}
\affiliation{Kobayashi-Maskawa Institute for the Origin of Particles and the Universe,
Nagoya University, Nagoya, 464-8602, Japan}

\date{\today}

\begin{abstract}
The chiral decomposition of \ac{AM} in
quantum chromodynamics offers a complementary perspective
on the spin structure of the nucleon.
While the difference between right- and left-handed
quark contributions to longitudinal \ac{OAM} probes
the quark correlation between longitudinal spin and longitudinal orbit,
its extension to transverse orbital motion
and its spatial structure remain less understood.
We construct the parity-odd partners of the \ac{AM} operators
by treating the Dirac field and the gluon field-strength tensor
within a common Lorentz-covariant framework, and 
show that they can be interpreted as the chiral \ac{AM} operators.
In our local gauge-invariant decomposition,
the gluon chiral intrinsic spin is absent,
while the gluon chiral \ac{OAM} vanishes 
by virtue of the four-dimensional Schouten identity.
Using the quantum phase-space formalism,
we derive the transverse spatial distributions
of chiral \ac{AM}, including chiral \ac{OAM}, chiral intrinsic spin,
and chiral total angular momentum, in polarized nucleons.
Longitudinal boosts from the Breit frame induce 
a spin-independent monopole in the longitudinal components, 
whereas the transverse components remain purely dipolar and integrate to zero.
In the \ac{LF} formalism,
we identify the transverse chiral \ac{OAM}
with a quark correlation between longitudinal spin and transverse orbital motion.
We further demonstrate that matching its instant-form and \ac{LF}
distributions in the infinite momentum frame requires the inclusion
of the chiral energy-dipole contribution.
\end{abstract}

\maketitle

\flushbottom

\acresetall

\section{Introduction}
\label{sec:1}

Understanding how the intrinsic spins and orbital motions
of quarks and gluons give rise to the spin of the nucleon
remains one of the central questions in \ac{QCD}.
This question attracted particular attention following
the polarized deep-inelastic scattering measurements
by the European Muon Collaboration,
which indicated that quark and antiquark helicities
account for only a small fraction of the proton
spin~\cite{EuropeanMuon:1987isl,EuropeanMuon:1989yki}.
Since then, considerable theoretical and experimental effort 
has been devoted to determining the individual contributions
of quarks and gluons to the nucleon spin
(see Ref.~\cite{Deur:2018roz} for a review).
Increasing attention has also been paid to the spatial
distributions of these contributions inside the nucleon.
Both aspects constitute important objectives of the scientific program
at the Electron-Ion Collider~\cite{AbdulKhalek:2021gbh}.

The decomposition of the \ac{QCD} \ac{AM} operator
into quark and gluon contributions has been extensively studied,
with particular emphasis on the role of gauge invariance
in the canonical~\cite{Jaffe:1989jz}
and kinetic~\cite{Ji:1996ek} decompositions,
as well as on the nonlocal gauge-invariant extensions~\cite{Mankiewicz:1996zr,Chen:2008ag,Chen:2009mr,Wakamatsu:2010cb,Wakamatsu:2011mb,Hatta:2011zs,Lorce:2012ce,Lorce:2013gxa}
(see Ref.~\cite{Leader:2013jra} for a review).
Considerable progress has also been made in understanding
the longitudinal and transverse spin sum rules
of the nucleon~\cite{Harindranath:2001rc,
Bakker:2004ib,Leader:2011cr,Ji:2012vj,
Harindranath:2013goa,Ji:2020hii,Lorce:2021gxs}
and in mapping the spatial distributions of the individual
\ac{AM} contributions~\cite{Lorce:2017wkb,Lorce:2025pxt,Lorce:2026gud}.
Further insight into the spin structure of the nucleon
can be gained by considering correlations
between the intrinsic spin and orbital motion
of its constituents~\cite{Burkardt:2005hp,Lorce:2011kd,Lorce:2015sqe}.
In particular, in the \ac{LF} formalism,
the sum of the right- and left-handed quark contributions
to the longitudinal \ac{OAM} enters the nucleon spin sum rule,
whereas their difference measures the correlation
between the longitudinal spin and longitudinal \ac{OAM}
of the same quark~\cite{Lorce:2014mxa,Lorce:2025ayr,Kim:2026tqr}.
An analogous construction based on a generalized quark transversity operator
leads to correlations between the quark spin and \ac{OAM}
projected along the same transverse axis~\cite{Bhoonah:2017olu}.
These longitudinal and transverse correlations
correspond to the diagonal components of the quark
spin-orbit correlation matrix.
This naturally raises the question of how off-diagonal
correlations, particularly those between longitudinal
spin and transverse \ac{OAM}, can be characterized
for quarks and gluons at the level of local
\ac{QCD} operators.

The appearance of quark chirality in the longitudinal
spin-orbit correlation motivates a closer examination
of the chiral structure of \ac{QCD} \ac{AM} operators.
The familiar decomposition of Dirac fields into right- and left-handed components~\cite{Weyl:1929fm}
(see Refs.~\cite{Dreiner:2008tw,Pal:2010ih} for reviews) 
extends to fields of arbitrary spin transforming 
in suitable representations of the Lorentz group~\cite{Joos:1962qq,Weinberg:1964cn,Weinberg:1964ev,Gomez-Avila:2013qaa,Napsuciale:2013yda,Cosyn:2025gmp}. 
In particular, the gluon \ac{FST} admits a decomposition into self-dual and 
anti-self-dual components~\cite{Agullo:2018iya,Belitsky:2004cz}. 
This decomposition has proved useful in the construction 
of effective field theories~\cite{Alonso:2014rga,Henning:2015alf,Li:2020gnx,Harlander:2023psl,Harlander:2023ozs}, 
the renormalization of composite \ac{QCD} operators~\cite{Ferretti:2004ba,Beisert:2004fv,Braun:2009vc,Ji:2014eta}, 
and the study of higher-twist hadron distribution amplitudes~\cite{Braun:2008ia,Braun:2017liq}. 
Treating the quark Dirac field and the gluon \ac{FST} 
in a common framework allows us to ask whether 
the two sectors contribute to the same local spin-orbit correlations.

Beyond the operator-level decomposition,
one may ask how the chiral structure of \ac{AM} manifests itself in position space.
The distinction between integrated \ac{AM} and its local spatial distribution 
was emphasized in Ref.~\cite{Lorce:2017wkb}, 
where the spatial distributions of longitudinal components 
of \ac{OAM} and intrinsic spin were investigated 
in the \ac{IF} and \ac{LF} formalisms. 
Subsequent studies have clarified the role of the relativistic center~\cite{Lorce:2021gxs} 
and extended the analysis to transverse \ac{TAM} (spatial rotation) and energy-dipole (boost) distributions~\cite{Lorce:2025pxt,Lorce:2026gud}. 
The spatial structure of chiral \ac{AM}, however,
has so far been explored primarily in the context
of quark longitudinal spin-orbit correlations~\cite{Lorce:2025ayr,Bhattacharya:2024wtg}.

In this work, we investigate the chiral structure
of \ac{QCD} \ac{AM} and its spatial distribution
inside the nucleon.
In Sec.~\ref{sec:2}, we develop a unified description
of Dirac field and gluon \ac{FST} chirality and construct
the parity-odd partners of the \ac{AM} operators.
We examine their operator identities and
divergence relations, and revisit the interpretation
in terms of quark spin-orbit correlations
in the \ac{LF} formalism.
In Sec.~\ref{sec:3}, we employ the quantum phase-space
formalism to derive the spatial distributions
of chiral \ac{AM} in polarized nucleons.
This formalism has previously been applied to
electromagnetic and axial-vector currents~\cite{Lorce:2020onh,
Kim:2021kum,Lorce:2022jyi,Kim:2022bia,
Chen:2022smg,Hong:2023tkv,Chen:2023dxp,
Chen:2024oxx,Chen:2024ksq},
the \ac{EMT}~\cite{Lorce:2018egm,Kim:2022wkc,
Won:2022cyy,Won:2025dgc,Won:2026ljg,Lee:2026gxb},
and \ac{AM}~\cite{Lorce:2017wkb,Lorce:2021gxs,
Lorce:2025pxt,Lorce:2026gud}.
We explore the dependence of these distributions
on longitudinal boosts and establish the connection
between the \ac{IF} and \ac{LF} descriptions
in the \ac{IMF}.
Section~\ref{sec:4} summarizes our findings.
The Wigner rotation angles for general kinematics
are derived in Appendix~\ref{appendix:wigner_rotation_angles}.

Throughout this work, we adopt
$g^{\mu\nu}=\mathrm{diag}(1,-1,-1,-1)$
and $\epsilon_{0123}=\epsilon^{123}=\epsilon_{\perp}^{12}=+1$.
Symmetrization and antisymmetrization of Lorentz indices
are defined without normalization factors, i.e.,
$a^{\{\mu}b^{\nu\}}:=a^{\mu}b^{\nu}+a^{\nu}b^{\mu}$
and $a^{[\mu}b^{\nu]}:=a^{\mu}b^{\nu}-a^{\nu}b^{\mu}$,
whereas products of noncommuting operators
are symmetrized as $AB\mapsto(AB+BA)/2$.
We use 
$\overrightarrow{D}_{\mu}=\overrightarrow{\partial}_{\mu}-igA_{\mu}$ and
$\overleftarrow{D}_{\mu}=\overleftarrow{\partial}_{\mu}+igA_{\mu}$,
with $\overleftrightarrow{D}^{\mu}:=\overrightarrow{D}^{\mu}-\overleftarrow{D}^{\mu}$.
In addition, 
we adopt the \ac{LF} coordinates
$v^{\pm}=(v^{0}\pm v^{3})/\sqrt{2}$
and use the simple notation
$\bar{\bm{x}}=(x^{-},\bm{x}_{\perp})$
and $\bar{\bm{p}}=(p^{+},\bm{p}_{\perp})$,
with $\bar{\bm{p}}\cdot\bar{\bm{x}}:=p^{+}x^{-}-\bm{p}_{\perp}\cdot\bm{x}_{\perp}$.

\section{Chiral structure in QCD}
\label{sec:2}

The $(j,0)\oplus(0,j)$ representation of the Lorentz group consists of 
two $(2j+1)$-dimensional irreducible representations, 
$(j,0)$ and $(0,j)$~\cite{Weinberg:1964cn,Weinberg:1964ev}.
For $j>0$, the two irreducible subspaces can be distinguished
by a generalized chirality operator $\chi^{(j)}$,
which commutes with the Lorentz generators,
anticommutes with the parity operator, 
and satisfies 
$[\chi^{(j)}]^2=\mathds{1}$~\cite{Gomez-Avila:2013qaa,Napsuciale:2013yda,Napsuciale:2015kua}.
The corresponding chiral projection operators are defined as
\begin{align}
    P_{R/L}^{(j)}
&:= \frac{1}{2}\bigl(\mathds{1}\pm\chi^{(j)}\bigr),
&   P_{R}^{(j)}+P_{L}^{(j)}
& = \mathds{1},
\end{align}
which satisfy the idempotency and orthogonality relations
\begin{align}
    [P_{R/L}^{(j)}]^2
& = P_{R/L}^{(j)},
&   P_{R}^{(j)}P_L^{(j)}
& = 0.
\label{property_chiral_projection_operator}
\end{align}
Accordingly, a field $\Phi^{(j)}$ transforming in this reducible representation admits the chiral decomposition
\begin{align}
&   \Phi^{(j)}
  = \Phi_{R}^{(j)}+\Phi_{L}^{(j)},
&   \Phi_{R/L}^{(j)}
&:= P_{R/L}^{(j)}\Phi^{(j)},
&   \chi^{(j)}\Phi_{R/L}^{(j)}
& = \pm\Phi_{R/L}^{(j)}.
\label{chiral_operator}
\end{align}
Throughout this work, 
we adopt the convention that the left- and right-handed components 
transform in the $(j,0)$ and $(0,j)$ representations, respectively.

In \ac{QCD}, this general construction applies to the Dirac field $\psi$ and 
the gluon \ac{FST} $F^{A,\mu\nu}$, 
which transform in the $(1/2,0)\oplus(0,1/2)$ and $(1,0)\oplus(0,1)$ representations, 
respectively~\cite{Beisert:2004fv,Braun:2008ia,Braun:2017liq}.
In the antisymmetric tensor representation,
the spin-$1$ chirality operator can be expressed
in terms of the Hodge star operator~\cite{Napsuciale:2013yda}%
\footnote{Our convention $\epsilon_{0123}=+1$ differs from
the convention $\epsilon^{0123}=+1$ adopted in Ref.~\cite{Napsuciale:2013yda},
which accounts for the apparent sign difference in the spin-$1$ chirality operator.}.
With our conventions, we identify
\begin{align}
    \Phi^{(1/2)}
&:= \psi,
&   \Phi^{(1)}
&:= F^{A,\mu\nu},
    \notag\\
    \chi^{(1/2)}
&:= \gamma_5,
&   \chi^{(1)}
&:= -i\star,
\end{align}
where $\star$ is the Hodge star operator defining the dual \ac{FST} in \ac{4D} Minkowski space, i.e.,
$\star F^{A,\mu\nu}=\tilde{F}^{A,\mu\nu}:=\frac{1}{2}\epsilon^{\mu\nu\alpha\beta}F_{\alpha\beta}^{A}$, 
with $\star^{2}=-\mathds{1}$.
For simplicity, 
the adjoint color index $A$ is suppressed 
in what follows unless explicitly required.
This construction reproduces the conventional Weyl projections 
for the Dirac field~\cite{Weyl:1929fm} and Weyl-like spin-$1$ projections 
for the gluon \ac{FST}~\cite{Braun:2008ia,Braun:2017liq,Li:2020gnx,Harlander:2023psl},
\begin{align}
    \psi_{R/L}
&= \frac{1}{2}\bigl(\mathds{1}\pm\gamma_5\bigr)\psi,
&   F_{R/L}^{\mu\nu}
&= \frac{1}{2}\bigl(\mathds{1}\mp i\star\bigr)F^{\mu\nu}.
\label{chiral_decomposition}
\end{align}
For the gluon FST, 
the chirality eigenvalue equations in Eq.~\eqref{chiral_operator} are equivalent to the self- and anti-self-duality relations
$\star F_{R/L}^{\mu\nu}=\pm iF_{R/L}^{\mu\nu}$, respectively.

The chiral components of the Dirac field and the gluon \ac{FST}
belong to invariant subspaces of their respective
proper Lorentz representations.
Parity interchanges the two chiral sectors~\cite{Gomez-Avila:2013qaa,Napsuciale:2013yda},
$\Pi\chi^{(j)}\Pi^{-1}=-\chi^{(j)}$
and hence
$\Pi P_{R/L}^{(j)}\Pi^{-1}=P_{L/R}^{(j)}$.
For the gluon \ac{FST}, this follows from
$\Pi\star\Pi^{-1}=-\star$.
The Hodge dual itself, however, preserves chirality,
as it acts diagonally on the two chiral subspaces.
To construct Lorentz-invariant chiral bilinears,
we introduce the corresponding conjugate fields
\begin{align}
    \bar{\Phi}^{(1/2)}
&:= \bar{\psi}
  = \psi^{\dagger}\gamma^{0},
&   \bar{\Phi}^{(1)}
&:= \bar{F}^{\mu\nu}
  = (F^{\mu\nu})^{\dagger}.
\end{align}
The conjugates of the individual chiral components are then given by
\begin{align}
    \bar{\Phi}_{R/L}^{(1/2)}
& = \bar{\psi}_{R/L}
  = \bar{\psi}
    P_{L/R}^{(1/2)},
&   \bar{\Phi}_{R/L}^{(1)}
& = \bar{F}_{R/L}^{\mu\nu}
  = P_{L/R}^{(1)}
    \bar{F}^{\mu\nu},
\end{align}
where the Hermitian gluon \ac{FST} satisfies $\bar{F}_{R/L}^{\mu\nu}=F_{L/R}^{\mu\nu}$.
The orthogonality of the chiral projectors in Eq.~\eqref{property_chiral_projection_operator} yields
\begin{align}
    \bar{\psi}_{R/L}
    \psi_{R/L}
& = \bar{\psi}
    P_{L/R}^{(1/2)}
    P_{R/L}^{(1/2)}
    \psi
  = 0, 
&   \bar{F}_{R/L}^{\mu\nu}
    F_{R/L,\mu\nu}
& = \bar{F}^{\mu\nu}
    P_{L/R}^{(1)}
    P_{R/L}^{(1)}
    F_{\mu\nu}
  = 0,
\end{align}
where the latter equality follows from the \ac{4D}
Hodge dual identity $(\star A)^{\mu\nu}B_{\mu\nu}=A^{\mu\nu}(\star B)_{\mu\nu}$.
It is worth emphasizing that Hermitian conjugation commutes
with the Hodge dual.
The reversal of chirality under Hermitian conjugation
thus originates from the factor $-i$ in the gluon
chirality operator.

We now consider formal global chiral rotations generated by
$U_{5}^{(j)}(\alpha):=e^{-i\alpha\chi^{(j)}}$,
under which $\Phi^{(j)}\to U_{5}^{(j)}(\alpha)\Phi^{(j)}$ and $\Phi^{(j)}_{R/L}\to e^{\mp i\alpha}\Phi^{(j)}_{R/L}$.
For spin-$1$, the corresponding transformation
takes the form of a duality rotation~\cite{Misner:1957mt}.
\begin{align}
    F^{\mu\nu}
    \longrightarrow
    F^{\mu\nu}\cos{\alpha}
  - \tilde{F}^{\mu\nu}\sin{\alpha},
\end{align}
familiar from source-free Maxwell theory~\cite{Misner:1957mt,Deser:1976iy,Agullo:2018iya}.
While the quark kinetic term in the \ac{QCD} Lagrangian is invariant under
the axial rotation of the quark fields,
the quark mass term and the \ac{YM} term
transform under their respective rotations as
\begin{alignat}{4}
    \bar{\psi}m\psi
&   \longrightarrow&
    e^{-2i\alpha}
    \bar{\psi}_{L}
    m
    \psi_{R}
& + &e^{+2i\alpha}
    \bar{\psi}_{R}
    m
    \psi_{L}, \\
    \hspace{-0.5cm}
    F^{\mu\nu}
    F_{\mu\nu}
&   \longrightarrow&
    e^{-2i\alpha}
    \bar{F}_{L}^{\mu\nu}
    F_{R,\mu\nu}
& + &e^{+2i\alpha}
    \bar{F}_{R}^{\mu\nu}
    F_{L,\mu\nu},
\end{alignat}
with the quark mass $m$.
Both terms are therefore non-invariant 
under the respective formal rotations, 
reflecting their analogous bilinear structures in the chiral basis.
For quarks, the axial rotation acts directly on the dynamical fields, 
and the mass term explicitly breaks the corresponding classical chiral symmetry.
For gluons, however, 
the \ac{FST} is constrained by the non-Abelian Bianchi identity,
and its duality rotation cannot, in general, be implemented
as a transformation of the gauge potential~\cite{Deser:1976iy}.
The chiral decomposition of the gluon \ac{FST}
is therefore understood here at the level of Lorentz
representations, independently of the existence
of a corresponding dynamical symmetry.
Thus, throughout this work, 
the term ``chiral'' partner refers to the algebraic relation between operators constructed from opposite combinations of their right- and left-handed components. 

\subsection{Chiral angular momentum}
\label{sec:21}

In \ac{QFT},
the Noether current associated with Lorentz transformations is a rank-three tensor called the \ac{GAT}.
In \ac{QCD}, we adopt a decomposition of the \ac{GAT} into local and gauge-invariant operators, 
namely, as the sum of \ac{GOT} $L^{\mu\alpha\beta}(z)$ and \ac{GST} $S^{\mu\alpha\beta}(z)$~\cite{Leader:2013jra,Lorce:2017wkb,Lorce:2025pxt,Lorce:2026gud}
\begin{align}
    J^{\mu\alpha\beta}(z)
& = L^{\mu\alpha\beta}(z)
  + S^{\mu\alpha\beta}(z).
    \label{def:GAT}
\end{align}
Note that the decomposition of the \ac{GAT} is not unique.
The corresponding rank-3 tensors are given by~\cite{Lorce:2017wkb}
\begin{align}
    L^{\mu\alpha\beta}
&:= z^{\alpha}
    T^{\mu\beta}
  - z^{\beta}
    T^{\mu\alpha},
&   S^{\mu\alpha\beta}
&:= \frac{1}{2}
    \epsilon^{\mu\alpha\beta\lambda}
    \bar{\psi}
    \gamma_{\lambda}\gamma_{5}
    \psi.
    \label{def:GOT_and_GST}
\end{align}
$T^{\mu\nu}$ denotes the \ac{EMT} for which we adopt the local, gauge-invariant, and asymmetric form
\begin{align}
    T^{\mu\nu}
  = \bar{\psi}
    \gamma^{\mu}
    \frac{i}{2} 
    \overleftrightarrow{D}^{\nu}
    \psi
  + F^{\mu\rho}
    F_{\rho}^{\phantom{\rho}\nu}
  - \frac{1}{4} g^{\mu\nu} 
    F^{\rho\lambda}
    F_{\lambda\rho}.
\end{align}
In this local and gauge-invariant decomposition, 
the gluon \ac{GST} vanishes identically, i.e., $S_{g}^{\mu\alpha\beta}=0$ 
(see Refs.~\cite{Chen:2008ag,Chen:2009mr,Wakamatsu:2010cb,Wakamatsu:2011mb,Hatta:2011zs,Lorce:2012ce} for the gluon intrinsic spin 
and Ref.~\cite{Leader:2013jra} for a review).
Consequently, the gluon \ac{GAT} is entirely represented by the \ac{GOT}, 
which accounts for the gluon \ac{TAM}~\cite{Ji:1996ek} rather than its \ac{OAM} 
alone~\cite{Jaffe:1989jz}.

In parallel, we define the parity-odd partner of the \ac{GAT} as~\cite{Lorce:2026wrb}
\begin{align}
    J_{5}^{\mu\alpha\beta}(z)
& = L_{5}^{\mu\alpha\beta}(z)
  + S_{5}^{\mu\alpha\beta}(z),
    \label{def:PGAT}
\end{align}
where the parity-odd \ac{GOT} and \ac{GST} are given by
\begin{align}
    L_{5}^{\mu\alpha\beta}
&:= z^{\alpha}
    T_{5}^{\mu\beta}
  - z^{\beta}
    T_{5}^{\mu\alpha},
&
    S_{5}^{\mu\alpha\beta}
&:= \frac{1}{2}
    \epsilon^{\mu\alpha\beta\lambda}
    \bar{\psi}
    \gamma_{\lambda}
    \psi.
\label{chiral_AM_operator_density}
\end{align}
$T_{5}^{\mu\nu}(z)$ is the \ac{POET}~\cite{Lorce:2014mxa}
\begin{align}
    T_{5}^{\mu\nu}
  = \bar{\psi}
    \gamma^{\mu}
    \gamma_{5}
    \frac{i}{2} 
    \overleftrightarrow{D}^{\nu}
    \psi
  + i\tilde{F}^{\mu\rho}
    F_{\rho}^{\phantom{\rho}\nu}
  - \frac{1}{4} g^{\mu\nu} 
    i\tilde{F}^{\rho\lambda}
    F_{\lambda\rho}.
\end{align}
In \ac{4D} Minkowski space, its gluon contribution vanishes identically,
\begin{align}
    T_{5g}^{\mu\nu}
    (z)
& = i\tilde{F}^{\mu\lambda}
    (z)
    F_{\lambda}^{\phantom{\lambda}\nu}
    (z)
  - \frac{i}{4}
    g^{\mu\nu}
    \tilde{F}^{\rho\lambda}
    (z)
    F_{\lambda\rho}
    (z)
  = 0,
\label{Schouten identity}
\end{align}
as a consequence of the Schouten identity~\cite{Lorce:2025ayr,Kim:2026tqr}.
The parity-odd \ac{GST} in the present decomposition
contains only the quark contribution,
i.e., $S_{5g}^{\mu\alpha\beta}=0$.
The gluon contribution to the parity-odd \ac{GAT}
therefore vanishes at the local operator level,
$J_{5g}^{\mu\alpha\beta}=0$.
We nevertheless formally retain the gluon contribution
to the \ac{POET} wherever appropriate.

\subsubsection{Chiral decomposition}

In analogy with the chiral decomposition of the vector and axial-vector currents,
we express the \ac{GAT} and its parity-odd partner in terms of their chiral components as
\begin{align}
    \begin{pmatrix}
    J^{\mu\alpha\beta} \\
    J_{5}^{\mu\alpha\beta}
    \end{pmatrix}
&=  \begin{pmatrix}
        1   &   1\\
        1   &   -1
    \end{pmatrix}
    \begin{pmatrix}
    J_{R}^{\mu\alpha\beta}  \\  
    J_{L}^{\mu\alpha\beta}
    \end{pmatrix},
    \label{chiral_TAM_operator_density}
\end{align}
where
\begin{align}
    J_{R/L}^{\mu\alpha\beta}
&:= L_{R/L}^{\mu\alpha\beta}
    \pm 
    S_{R/L}^{\mu\alpha\beta}.
\end{align}
The upper (lower) sign corresponds to the right- (left-)handed component.
The chiral components of the \ac{GOT} and \ac{GST} are defined as
\begin{align}
    L_{R/L}^{\mu\alpha\beta}
&:= z^{\alpha}
    T_{R/L}^{\mu\beta}
  - z^{\beta}
    T_{R/L}^{\mu\alpha}, 
&   S_{R/L}^{\mu\alpha\beta}
&:= \frac{1}{2}
    \epsilon^{\mu\alpha\beta\lambda}
    \bar{\psi}_{R/L}
    \gamma_{\lambda}
    \psi_{R/L},
\end{align}
where $T_{R/L}^{\mu\nu}:=(T^{\mu\nu}\pm T_{5}^{\mu\nu})/2$
are the chiral components of the \ac{EMT}. 
In view of the decomposition in Eq.~\eqref{chiral_TAM_operator_density},
we interpret the parity-odd \ac{GOT}, \ac{GST}, and \ac{GAT}
as the chiral partners of their ordinary counterparts.
For clarity, the terms chiral \ac{GOT}, chiral \ac{GST},
and chiral \ac{GAT} are reserved for these partners,
as distinct from the individual right- and left-handed components.

Notably, the orbital and intrinsic spin contributions enter
with opposite relative signs in the right- and left-handed components of the \ac{GAT}.
This distinction originates from their different transformation properties under parity $\Pi$.
Suppressing the parity transformation of the Lorentz indices and spacetime coordinates for brevity,
parity interchanges the right- and left-handed \ac{GOT}, i.e., $L_{R}^{\mu\alpha\beta} \xleftrightarrow{\Pi} L_{L}^{\mu\alpha\beta}$,
whereas the corresponding \ac{GST} acquire an additional minus sign, i.e., $S_{R}^{\mu\alpha\beta} \xleftrightarrow{\Pi} -S_{L}^{\mu\alpha\beta}$,
because of the Levi-Civita tensor appearing in their definition.
Thus, the opposite relative sign naturally appears to guarantee 
that parity interchanges the right- and left-handed \ac{GAT},
$J_{R}^{\mu\alpha\beta} \xleftrightarrow{\Pi} J_{L}^{\mu\alpha\beta}$.

\subsubsection{Divergences of the chiral components}
\label{sec.:232}

Taking the divergence of Eq.~\eqref{chiral_TAM_operator_density},
we can express the same sum-and-difference structure 
for the divergences of the \ac{GAT} and its parity-odd partner.
Using the \ac{QCD} equations of motion 
and the antisymmetric relations of the \ac{EMT} and \ac{POET}~\cite{Jaffe:1989jz,Shore:1999be,Leader:2013jra,Lorce:2014mxa,Lorce:2017wkb},
we obtain the following expressions for the divergences of the quark \ac{GAT} and the quark chiral \ac{GAT}  
\begin{align}
    \partial_{\mu}
    J_{q}^{\mu\alpha\beta}
& = \partial_{\mu}
    \bigl(
    J_{q_{R}}^{\mu\alpha\beta}
  + J_{q_{L}}^{\mu\alpha\beta}
    \bigr)
  = z^{[\alpha}
    g
    \bar{\psi}
    \gamma^{\mu}
    T^{A}F_{\phantom{A,}\mu}^{A,\phantom{\mu}\beta]}
    \psi,\notag\\
    \partial_{\mu}
    J_{5 q}^{\mu\alpha\beta}
& = \partial_{\mu}
    \bigl(
    J_{q_{R}}^{\mu\alpha\beta}
  - J_{q_{L}}^{\mu\alpha\beta}
    \bigr)
  = z^{[\alpha}
    g
    \bar{\psi}
    \gamma^{\mu}
    \gamma_ {5}
    T^{A}F_{\phantom{A,}\mu}^{A,\phantom{\mu}\beta]}
    \psi  
    + m
    \bar{\psi}
    i\sigma^{\alpha\beta}
    \gamma_{5}
    \psi  
  - m
    z^{[\alpha}
    \bar{\psi}
    \gamma_{5}
    \overleftrightarrow{D}^{\beta]}
    \psi,
\end{align}
where the corresponding chiral components are 
\begin{align}
    \partial_{\mu}
    J_{q_{R/L}}^{\mu\alpha\beta}
& = z^{[\alpha}
    g
    \bar{\psi}_{R/L}
    \gamma^{\mu}
    T^{A}F_{\phantom{A,}\mu}^{A,\phantom{\mu}\beta]}
    \psi_{R/L}  
    \mp
    \frac{m}{2}
    \bigl(
    \bar{\psi}_{R}
    i\sigma^{\alpha\beta}
    \psi_{L}
  - \bar{\psi}_{L}
    i\sigma^{\alpha\beta}
    \psi_{R}
    \bigr)
    \pm
    \frac{m}{2}
    z^{[\alpha}
    \bigl(
    \bar{\psi}_{R}
    \overleftrightarrow{D}^{\beta]}
    \psi_{L}
    -
    \bar{\psi}_{L}
    \overleftrightarrow{D}^{\beta]}
    \psi_{R}
    \bigr).
    \label{eq:chiral_GAT_divergence_components}
\end{align}
The first term represents the Lorentz-like color-force torque density
associated with each chirality,
whereas the remaining terms are mass-induced chiral-odd contributions
originating from the spin and orbital parts in the chiral \ac{GAT}.

Similarly, the divergences of the gluon chiral \ac{GAT} are expressed as 
\begin{align}
    \partial_{\mu}
    J_{g_{R/L}}^{\mu\alpha\beta}
& = \frac{1}{2}
    z^{[\alpha}
    (D_{\mu}F^{\mu\lambda})
    F_{R/L,\lambda}^{\phantom{R/L,\lambda}\beta]}
  + z^{[\alpha}
    \bar{F}_{R/L}^{\mu\lambda}
    D_{\mu}
    F_{R/L,\lambda}^{\phantom{R/L,\lambda}\beta]}.
\end{align}
Using the \ac{QCD} equations of motion together with the Bianchi
and Schouten identities, we find 
\begin{align}
    \partial_{\mu}
    J_{g_{R}}^{\mu\alpha\beta}
  = \partial_{\mu}
    J_{g_{L}}^{\mu\alpha\beta}
  = - \frac{1}{2}  
    \partial_{\mu}
    J_{q}^{\mu\alpha\beta}.
\end{align}
Thus, in the sum of the right- and left-handed contributions,
\begin{align}
    \partial_{\mu}J^{\mu\alpha\beta}
& = \partial_{\mu}J_{q}^{\mu\alpha\beta}
  + \partial_{\mu}J_{g}^{\mu\alpha\beta}
  = 0,
&   \partial_{\mu}J_{5}^{\mu\alpha\beta}
& = \partial_{\mu}J_{5q}^{\mu\alpha\beta}
  + \partial_{\mu}J_{5g}^{\mu\alpha\beta}
    \neq 0,
    \label{eq:chiral_GAT_nonconservation}
\end{align}
the quark and gluon divergences exactly cancel,
ensuring the conservation of the total \ac{GAT},
whereas their difference does not vanish, 
implying that the gluon sector provides 
no compensating chiral color-force torque
in the present local decomposition, even in the chiral limit.

The divergence of the \ac{GST} precisely cancels
the antisymmetric part of the \ac{EMT}
arising from the divergence of the \ac{GOT}.
For their parity-odd partners, the corresponding cancellation
leaves an additional chiral-odd term proportional to the quark mass.
Using the \ac{QCD} equations of motion~\cite{Jaffe:1989jz,Shore:1999be,Leader:2013jra,Lorce:2014mxa,Lorce:2017wkb},
we express these relations in terms of the chiral components
of the \ac{GST} as
\begin{alignat}{3}
    \partial_{\mu}
    S^{\mu\alpha\beta}
& = \partial_{\mu}
    \bigl(
    S_{R}^{\mu\alpha\beta}
  - S_{L}^{\mu\alpha\beta}
&   \bigr)
& = - T^{[\alpha\beta]}
& = &\frac{1}{2}
    \epsilon^{\alpha\beta\mu\lambda}
    \partial_{\mu}
    \bigl(
    \bar{\psi}
    \gamma_{\lambda}
    \gamma_{5}
    \psi
    \bigr), \notag\\
    \partial_{\mu}
    S_{5}^{\mu\alpha\beta}
& = \partial_{\mu}
    \bigl(
    S_{R}^{\mu\alpha\beta}
  + S_{L}^{\mu\alpha\beta}
&   \bigr)
& = - T_{5}^{[\alpha\beta]}
  + m
    \bar{\psi}
    i\sigma^{\alpha\beta}
    \gamma_{5}
    \psi
& = &\frac{1}{2}
    \epsilon^{\alpha\beta\mu\lambda}
    \partial_{\mu}
    \bigl(
    \bar{\psi}
    \gamma_{\lambda}
    \psi
    \bigr),
\label{antisymmetric_relation}
\end{alignat}
where the antisymmetric parts of both the \ac{EMT}
and \ac{POET} receive only quark contributions.
The antisymmetric part of the \ac{EMT} is thus determined
by the divergence of the difference between the right-
and left-handed components of the \ac{GST},
whereas that of the \ac{POET} is determined
by the divergence of their sum, up to the chiral-odd mass term.
In the chiral limit, this additional term vanishes,
and the two relations take a parallel form.

\subsubsection{Chiral angular momentum operator on hypersurfaces}
\label{sec.:213}

The \ac{GAT} can be interpreted as the \ac{AM} operator density from which the \ac{AM} operators are constructed.
On the quantization hypersurface $\Sigma$, the \ac{AM} operator is defined by
\begin{align}
    J^{\alpha\beta}
&:= \int_{\Sigma}d\Sigma_{\mu}\,
    J^{\mu\alpha\beta}(z)
  = L^{\alpha\beta}
  + S^{\alpha\beta},
    \label{eq:AM_hypersurface}
\end{align}
where the \ac{OAM} $L^{\alpha\beta}$ and intrinsic spin $S^{\alpha\beta}$ tensors are\footnote{The rank-2 \ac{OAM} and intrinsic spin tensors are in general not separately conserved and may therefore depend on the hypersurface time.}
\begin{align}
    L^{\alpha\beta}
&:= \int_{\Sigma}d\Sigma_{\mu}\,
    L^{\mu\alpha\beta}(z),
&   S^{\alpha\beta}
&:= \int_{\Sigma}d\Sigma_{\mu}\,
    S^{\mu\alpha\beta}(z).
\end{align}
$d\Sigma_{\mu}$ denotes the directed hypersurface element,
which reduces to $d^{3}z\,\delta_{\mu}^{0}$ in the \ac{IF}
and $dz^{-}d^{2}z_{\perp}\,\delta_{\mu}^{+}$ in the \ac{LF},
corresponding to the quantization hypersurfaces
$z^{0}=\mathrm{const.}$ and $z^{+}=\mathrm{const.}$, respectively
(see Refs.~\cite{Ji:1995ft,Ji:2001xd,Ji:2012ux,Ji:2014vha,Li:2015hew,Ji:2018pic,Ma:2021yqx,Ji:2026sns,Ravikumar:2026fww}
for a continuous interpolation between the two forms of quantization).

Analogously, we define the chiral \ac{AM} operator by\footnote{The chiral \ac{AM} operator generally depends
on the hypersurface time, owing to the nonconservation of the chiral \ac{GAT}.}
\begin{align}
    J_{5}^{\alpha\beta}
&:= \int_{\Sigma}d\Sigma_{\mu}\,
    J_{5}^{\mu\alpha\beta}(z)
  = L_{5}^{\alpha\beta}
  + S_{5}^{\alpha\beta},
    \label{eq:chiral_AM_hypersurface}
\end{align}
where
\begin{align}
    L_{5}^{\alpha\beta}
&:= \int_{\Sigma}
    d\Sigma_{\mu}\,
    L_{5}^{\mu\alpha\beta}(z),
&   S_{5}^{\alpha\beta}
&:= \int_{\Sigma}d\Sigma_{\mu}\,
    S_{5}^{\mu\alpha\beta}(z).
\label{chiral_OAM_and_spin_operator}
\end{align}
Thus, the integrated ordinary and chiral \ac{AM} operators
satisfy the same sum-and-difference structure, 
according to Eq.~\eqref{chiral_TAM_operator_density},
\begin{align}
    \begin{pmatrix}
    J^{\alpha\beta}  \\
    J_{5}^{\alpha\beta}
    \end{pmatrix}
&=  \begin{pmatrix}
        1   &   1\\
        1   &   -1
    \end{pmatrix}
    \begin{pmatrix}
    J_{R}^{\alpha\beta}  \\  
    J_{L}^{\alpha\beta}
    \end{pmatrix}.
    \label{chiral_AM_operator}
\end{align}
The corresponding right- and left-handed operators
are obtained by integrating the chiral rank-3 tensors,
\begin{align}
    J_{R/L}^{\alpha\beta}
&:= \int_{\Sigma}d\Sigma_{\mu}\,
    J_{R/L}^{\mu\alpha\beta}(z).
\end{align}

The \ac{AM} operators $J^{\alpha\beta}$ serve 
as the generators of Lorentz transformations, 
decomposed into the spatial rotation and boost generators defined as
\begin{align}
    J^{i}
& = \frac{1}{2}\epsilon^{ijk}J^{jk},
&   K^{i}
& = J^{0i}.
\end{align}
Although their chiral partners are not associated with
any corresponding spacetime symmetries,
we define the chiral rotation and boost operators
by the same projections of $J_{5}^{\alpha\beta}$.
Both the rotation and boost sectors inherit
the sum-and-difference structure of Eq.~\eqref{chiral_AM_operator}.
Our discussion focuses primarily on the chiral \ac{TAM},
chiral \ac{OAM}, and chiral intrinsic spin operators.
The chiral boost operator enters our discussion only
in the context of the \ac{IF}-\ac{LF} matching
in Sec.~\ref{sec:342}.
For discussions of the physical interpretation of boost operators
and their spatial distributions,
see Refs.~\cite{Lorce:2018zpf,Lorce:2021gxs}
and Refs.~\cite{Lorce:2025pxt,Lorce:2026gud}, respectively.

\subsubsection{Light-front formalism: correlations of longitudinal spin with angular momentum}
\label{sec.:214}

Choosing the \ac{LF} hypersurface $z^{+}=\mathrm{const.}$
in Eqs.~\eqref{eq:AM_hypersurface} and~\eqref{eq:chiral_AM_hypersurface},
we obtain the \ac{LF} \ac{AM} operator and its chiral partner,
\begin{align}
    J^{\alpha\beta}
& = \int dz^{-}d^{2}z_{\perp}\,
    J^{+\alpha\beta}(z),
&   J_{5}^{\alpha\beta}
& = \int dz^{-}d^{2}z_{\perp}\,
    J_{5}^{+\alpha\beta}(z).
    \label{eq:AM_light_front}
\end{align}
The quark and gluon contributions, together
with their chiral components, are obtained
by the same \ac{LF} integration.
Adopting the Kogut--Soper convention~\cite{Kogut:1969xa},
we define the longitudinal and transverse \ac{LF} rotation
and boost generators as~\cite{Lorce:2018zpf}
\begin{align}
    \mathcal{J}^{+}
&:= \frac{1}{2}
    \epsilon_{\perp}^{ij}J^{ij},
&   \mathcal{J}^{i}
&:= \epsilon_{\perp}^{ij}J^{-j},
&   \mathcal{B}^{-}
&:= J^{+-},
&   \mathcal{B}^{i}
&:= J^{+i}, \notag\\
    \mathcal{J}_{5}^{+}
&:= \frac{1}{2}
    \epsilon_{\perp}^{ij}
    J_{5}^{ij},
&   \mathcal{J}_{5}^{i}
&:= \epsilon_{\perp}^{ij}
    J_{5}^{-j},
&   \mathcal{B}_{5}^{-}
&:= J_{5}^{+-},
&   \mathcal{B}_{5}^{i}
&:= J_{5}^{+i},
\end{align}
where the corresponding orbital and intrinsic spin contributions are defined analogously.
Since the transverse \ac{LF} rotation generators commute
with each other, $[\mathcal{J}^{1},\mathcal{J}^{2}]=0$,
the three \ac{LF} rotation generators do not form
an $\mathfrak{su}(2)$ algebra.\footnote{Genuine \ac{LF} spin operators
can be constructed from the Pauli--Luba\'nski pseudovector
(see Refs.~\cite{Harindranath:2001rc,Harindranath:2013goa}).}
Although the corresponding chiral partners do not generate Poincar\'e transformations, 
we similarly define the chiral \ac{LF} rotation and boost operators.

An important application of the chiral partner of the \ac{LF} \ac{OAM} is the study of longitudinal \ac{LF} spin-orbit correlations~\cite{Lorce:2011kd}.
In Ref.~\cite{Lorce:2014mxa}, 
the difference between the right- and left-handed quark longitudinal \ac{OAM} contributions was interpreted as the quark longitudinal \ac{LF} spin-orbit correlation
\begin{align}
    \mathcal{C}_{q}^{33}
    &:= \frac{1}{2}
    \epsilon_{\perp}^{ij}
    \int d^{2}z_{\perp}dz^{-}\,
    L_{5q}^{+ij}(z)
    = \mathcal{L}_{q_{R}}^{+}
    - \mathcal{L}_{q_{L}}^{+},
    \label{eq:LF_longitudinal_spin_orbit}
\end{align}
where $\mathcal{L}_{q_{R/L}}^{+}
=\frac{1}{2}\epsilon_{\perp}^{ij}\int d^{2}z_{\perp}dz^{-}\,L_{q_{R/L}}^{+ij}(z)$.
This interpretation follows from the relation between
chirality and longitudinal spin for the good and bad components of the quark field,
\begin{align}
    \chi^{(1/2)}\psi_{\pm}
& = \pm 2S_{(1/2)}^{3}\psi_{\pm},
&   \psi_{\pm}
&:= \frac{1}{2}\gamma^{\mp}\gamma^{\pm}\psi,
    \label{eq:LF_chirality_spin}
\end{align}
where $S_{(1/2)}^{k}:=\gamma^{0}\gamma^{k}\gamma_{5}/2$
with $k=1,2,3$ are the spin generators in the Dirac representation.
Since the quark longitudinal \ac{LF} \ac{OAM}
involves only the good components $\psi_{+}$,
the insertion of the chirality operator
amounts to weighting the quark \ac{OAM} by twice the longitudinal quark spin.
This naturally leads to the schematic notation $2L_{q}^{3}S_{q}^{3}$,
which represents a correlation rather than a conventional spin-orbit interaction in the \ac{QCD} Hamiltonian.
An analogous relation holds for the dynamical components of the gluon \ac{FST}, 
$\chi^{(1)}F^{+i}=(S_{(1)}^{3})^{ij}F^{+j}$, 
with $(S_{(1)}^{3})^{ij}=-i\epsilon_{\perp}^{ij}$.
The gluon \ac{EMT} and \ac{POET}, however, involve components other than $F^{+i}$, 
preventing the same direct spin-orbit interpretation for gluons.
Moreover, 
the Schouten identity in Eq.~\eqref{Schouten identity} 
implies that the gluon parity-odd \ac{GOT} vanishes identically.
Gluon longitudinal spin-orbit correlations can instead be investigated through nonlocal correlators 
such as $\tilde{F}^{+\mu}(z_{1})\mathcal{W}(z_{1},z_{2})F_{\mu}^{\phantom{\mu}+}(z_{2})$~\cite{Mukherjee:2015aja,More:2017zqp,Tan:2023vvi,Bhattacharya:2024sno,Bhattacharya:2024sck,Hatta:2024otc,Chakrabarti:2025qba,Sonia:2026qhq}, where $\mathcal{W}$ denotes the appropriate Wilson line.

The same reasoning applies to the transverse \ac{LF} chiral \ac{OAM}, 
whose quark contribution also involves only the good components $\psi_{+}$ despite the dynamical nature of the transverse \ac{LF} rotations.
We therefore introduce
\begin{align}
    \mathcal{C}_{q}^{i3}
&:= \epsilon_{\perp}^{ij}
    \int d^{2}z_{\perp}dz^{-}\,
    L_{5q}^{+-j}(z)
  = \mathcal{L}_{q_{R}}^{i}
  - \mathcal{L}_{q_{L}}^{i},
    \label{eq:LF_transverse_spin_orbit}
\end{align}
where $\mathcal{L}_{q_{R/L}}^{i}=
\epsilon_{\perp}^{ij}\int d^{2}z_{\perp}dz^{-}\,L_{q_{R/L}}^{+-j}(z)$.
In analogy with the longitudinal case,
this quantity measures the correlation between
the transverse \ac{LF} \ac{OAM} and longitudinal spin of the same quark,
schematically denoted by $2L_{q,\perp}^{i}S_{q}^{3}$.
It thus provides access to the off-diagonal components
of the quark spin-orbit correlation matrix.
For the same reasons discussed above,
this interpretation cannot be extended to the gluon sector
within the present local gauge-invariant decomposition.

The interpretation in terms of spin correlations
can be further extended to the intrinsic spin contribution.
For the longitudinal \ac{LF} component of the vector current,
the identity $(2S_{(1/2)}^{3})^{2}=1$ leads directly to the spin-spin correlation
$2S_{q}^{3}S_{q}^{3}$~\cite{Lorce:2014mxa}.
Using Eq.~\eqref{eq:LF_chirality_spin}, 
we can express the transverse components of the ordinary 
and chiral intrinsic spin densities as
\begin{align}
    \frac{1}{2}\bar{\psi}\gamma^{i}\gamma_{5}\psi
& = \psi_{-}^{\dagger}
    S_{(1/2)}^{i}\psi_{+}
  + \mathrm{h.c.},
&   \frac{1}{2}\bar{\psi}\gamma^{i}\psi
& = \psi_{-}^{\dagger}
    S_{(1/2)}^{i}
    \bigl(2S_{(1/2)}^{3}\bigr)\psi_{+}
  + \mathrm{h.c.}
    \label{eq:LF_transverse_spin_spin}
\end{align}
Despite the interference between the good and bad
quark components, the transverse chiral intrinsic spin
retains the same helicity weighting of the good component
and can therefore be interpreted as a spin-spin correlation
$2S_{q,\perp}^{i}S_{q}^{3}$.
Since the orbital and intrinsic spin contributions
carry the same helicity weighting,
their sum naturally measures the correlation between
the longitudinal spin and \ac{TAM} of the same quark,
$2J_{q}^{3}S_{q}^{3}$ and $2J_{q,\perp}^{i}S_{q}^{3}$
for the longitudinal and transverse components, respectively.
Within the present local gauge-invariant decomposition,
these spin-spin and spin-\ac{TAM} correlations
receive no gluon contributions.

\subsection{Matrix elements and parametrization}
\label{sec:22}

Having established the chiral \ac{AM} operators,
we now turn to their nucleon matrix elements,
which provide the basis for constructing the corresponding spatial distributions.
As shown in Eq.~\eqref{chiral_AM_operator_density},
the chiral \ac{OAM} operator density is expressed in terms of
the position-weighted \ac{POET},
whereas that of the chiral intrinsic spin is given 
by the dual of the vector current.
We therefore begin by parametrizing the off-forward
nucleon matrix elements of the \ac{POET} and the vector current.

For a generic local operator $O(x)$,
the nucleon matrix element 
\begin{align}
    \mathcal{M}_{s^{\prime}s}
    \left[O(x)\right]
 := \mel{p^{\prime},s^{\prime}}{O(x)}{p,s}
  = e^{i\Delta\cdot x}
    \bar{u}\left(p^{\prime},s^{\prime}\right)
    \Gamma[O]
    u\left(p,s\right),
\label{eq:ME}
\end{align}
is expressed in terms of the vertex $\Gamma[O]$,
decomposed into independent Lorentz structures consistent with 
the transformation properties of $O(x)$ and the discrete symmetries of \ac{QCD}~\cite{Cotogno:2019vjb}. 
$|p,s\rangle$ denotes a physical nucleon state
with four-momentum $p$ and canonical spin polarization $s$,
normalized as
$\braket{p^{\prime},s^{\prime}}{p,s}
=2P^{0}(2\pi)^{3}
\delta^{(3)}(\bm{p}^{\prime}-\bm{p})
\delta_{s^{\prime}s}$.
The Dirac spinors satisfy
$\bar{u}(p,s)u(p,s)=2M_N$,
where $M_N$ is the nucleon mass.
We also introduce the average momentum
$P:=(p^{\prime}+p)/2$,
the momentum transfer
$\Delta:=p^{\prime}-p$,
and $t:=\Delta^{2}$, 
with the on-shell conditions
$p^{2}=p^{\prime 2}=M_N^{2} \to P\cdot\Delta=0$.

We parametrize the vertices for the chiral \ac{GST} and the \ac{POET} as follows~\cite{Lorce:2014mxa}
\begin{align}
    \Gamma[S_{5}^{\mu\alpha\beta}]
& = \frac{1}{2}
    \epsilon^{\mu\alpha\beta\lambda}
    \Bigl[
    \gamma_{\lambda}F_{1}(t)
  + \frac{i\sigma_{\lambda\rho}\Delta^{\rho}}{2M_N}
    F_{2}(t)
    \Bigr],
    \label{chiralGST_parametrization}\\  
    \Gamma[T_{5}^{\mu\nu}]
& = \frac{P^{\{\mu}\gamma^{\nu\}}\gamma_{5}}{2}
    \tilde{A}(t)
  + \frac{P^{\{\mu}\Delta^{\nu\}}\gamma_{5}}{4M_N}
    \tilde{B}(t)
  + \frac{P^{[\mu}\gamma^{\nu]}\gamma_{5}}{2}
    \tilde{C}(t)
  + \frac{P^{[\mu}\Delta^{\nu]}\gamma_{5}}{4M_N}
    \tilde{D}(t)
  + M_N i\sigma^{\mu\nu}\gamma_{5}
    \tilde{F}(t).
\label{PoddEMT_parametrization}
\end{align}
The chiral \ac{GST} inherits 
the Dirac $F_{1}(t)$ and Pauli $F_{2}(t)$ form factors
from the vector current.
In contrast,
the \ac{POET} is characterized by five form factors,
$\tilde{A}(t)$, $\tilde{B}(t)$, $\tilde{C}(t)$, $\tilde{D}(t)$, and $\tilde{F}(t)$.
Since the \ac{POET} is not conserved, 
its form factors are not subject to normalization conditions associated with a conserved charge. 
Additional constraints arise from the \ac{QCD} equations of motion~\cite{Lorce:2014mxa}
\begin{align}
    \tilde{C}_{q}(t)
& = - F_{1}(t)
  + \frac{m}{M_{N}}
    \bigl[
    E_{T}(t)
  + 2\tilde{H}_{T}(t)
    \bigr],
    \notag\\
    \tilde{D}_{q}(t)
& = - F_{2}(t)
    - \frac{m}{M_{N}}
    2\tilde{H}_{T}(t),
    \notag\\
    \tilde{F}_{q}(t)
& = - \frac{1}{2}
    G_{E}(t)
  + \frac{m}{2M_{N}}
    \biggl[
    H_{T}(t)
  + E_{T}(t)
  + \frac{P^{2}}{M_{N}^{2}}
    2\tilde{H}_{T}(t)
    \biggr].
\label{EOM_POET_FF}
\end{align}
The Sachs electric and magnetic form factors are defined as
$G_E(t):=F_{1}(t)-\tau F_{2}(t)$ and $G_{M}(t):=F_{1}(t)+F_{2}(t)$, 
with $\tau:=-t/(4M_N^{2})$
\cite{Ernst:1960zza,Sachs:1962zzc}.
The tensor form factors
$H_T(t)$, $E_T(t)$, and $\tilde{H}_T(t)$
follow the standard parametrization of Ref.~\cite{Diehl:2001pm}.
On the other hand, in the gluon sector,
the algebraic identity in Eq.~\eqref{Schouten identity}
implies that all gluon \ac{POET} form factors vanish,
\begin{align}
    \tilde{A}_{g}(t)
    = \tilde{B}_{g}(t)
    = \tilde{C}_{g}(t)
    = \tilde{D}_{g}(t)
    = \tilde{F}_{g}(t)
    = 0.
\label{gluon_POET_FF_sum_rule}
\end{align}

In addition, we define the multipole form factors appearing in the \ac{POET} matrix elements in the \ac{2D} \ac{BF} as
\begin{align}
    \tilde{J}_{0}
& = \frac{P_{\mathrm{BF}}^{0}+M_{N}}{4M_{N}}
    \tilde{A}
  - \frac{\tau}{4}
    \tilde{B},
&
    \tilde{S}_{0}
& = - \frac{P_{\mathrm{BF}}^{0}+M_{N}}{4M_{N}}
    \tilde{C}
  + \frac{\tau}{4}
    \tilde{D}
  + \frac{P_{\mathrm{BF}}^{0}+M_{N}}{2P_{\mathrm{BF}}^{0}}
    \tilde{F},
    \notag\\
    \tilde{J}_{2}
& = - \frac{M_{N}}{2(P_{\mathrm{BF}}^{0}+M_{N})}
    \tilde{A}
  - \frac{1}{2}
    \tilde{B},
&
    \tilde{S}_{2}
& = \frac{M_{N}}{2(P_{\mathrm{BF}}^{0}+M_{N})}
    \tilde{C}
  + \frac{1}{2}
    \tilde{D}
  + \frac{M_{N}^{2}}{P_{\mathrm{BF}}^{0}(P_{\mathrm{BF}}^{0}+M_{N})}
    \tilde{F},
    \notag\\
    \tilde{D}_{1}
& = - \frac{M_{N}}{P_{\mathrm{BF}}^{0}}
    \tilde{F},
\end{align}
where the rest-frame energy $P_{\mathrm{BF}}^{0}=M_{N}\sqrt{1+\tau}$.
These multipole form factors provide a convenient basis for tracing 
how the \ac{2D} matrix elements are reorganized under longitudinal Lorentz boosts.
In particular, they elucidate the effects of Wigner rotations of the nucleon spin 
states and the contributions arising from the mixing 
of different matrix element components.

\subsection{Link with generalized parton distribution functions}
\label{sec:23}
The symmetric-traceless part of the \ac{POET}
is related to the second Mellin moments of the polarized \ac{GPDs}~\cite{Diehl:2003ny,Belitsky:2005qn,Goeke:2001tz,Guidal:2013rya,Lorce:2025aqp,Guo:2026swz},
\begin{align}
    \int_{-1}^{1} dx\,x\tilde{H}_{a}(x,\xi,t)
& = \tilde{A}_{a}(t),
&   \int_{-1}^{1} dx\,x\tilde{E}_{a}(x,\xi,t)
& = \tilde{B}_{a}(t),
\end{align}
where $\xi:=-\frac{\Delta\cdot n}{2(P\cdot n)}$ with the light-cone vector $n$.
Our convention for polarized gluon \ac{GPDs} is related to 
that of Ref.~\cite{Diehl:2003ny} by
\begin{align}
    F_{g}\big|_{\mathrm{here}}
& = \frac{1}{2x}
    F_{g}\big|_{\text{\cite{Diehl:2003ny}}},
    \label{eq:GPD_gluon_convention}
\end{align}
with $F_{g}=\{\tilde{H}_{g},\tilde{E}_{g}\}$.
Our second Mellin moments correspond to the first Mellin moments in Ref.~\cite{Diehl:2003ny}.
Furthermore,
charge conjugation symmetry makes both \ac{GPDs} even in $x$~\cite{Diehl:2003ny},
so their second Mellin moments vanish,
\begin{align}
    \int_{-1}^{1} dx\,x\tilde{H}_{g}(x,\xi,t)
& = \tilde{A}_{g}(t)
  = 0,
&   \int_{-1}^{1} dx\,x\tilde{E}_{g}(x,\xi,t)
& = \tilde{B}_{g}(t)
  = 0.
\label{second_Mellin_moments_gluon}
\end{align}
This argument based on charge conjugation symmetry 
independently confirms the result 
$\tilde{A}_{g}(t)=\tilde{B}_{g}(t)=0$ in Eq.~\eqref{gluon_POET_FF_sum_rule}, 
derived from the Schouten identity in Eq.~\eqref{Schouten identity}.

The chiral structure of the EMT is also closely associated with weak \ac{DVCS}, 
in which both vector and axial-vector operators enter 
the light-cone operator product expansion of electromagnetic 
and weak currents~\cite{Amore:2004ng,Coriano:2004bk,Psaker:2006gj}. 
In particular, their geometrical twist-2 moments can be naturally organized 
in terms of the \ac{EMT} and \ac{POET}. 
Weak hard exclusive processes may therefore 
probe the chiral structure of the nucleon.
A detailed investigation of this connection is currently underway.

\subsubsection{Gluon helicity and the local limit}
\label{sec:221}

Although the local gluon \ac{POET} vanishes identically,
its $++$ component admits a nontrivial gauge-invariant
extension along the light-ray.
In particular, the nonlocal gluon \ac{POET} exhibits
a chirally asymmetric bilinear structure,
\begin{align}
    T_{5g}^{++}(z_{1},z_{2})
&:= i\tilde{F}^{+i}(z_{1})
    \mathcal{W}(z_{1},z_{2})
    F_{i}^{\phantom{i}+}(z_{2}) \notag\\
& = \bar{F}_{R}^{+i}(z_{1})
    \mathcal{W}(z_{1},z_{2})
    F_{R,i}^{\phantom{R,i}+}(z_{2}) 
  - \bar{F}_{L}^{+i}(z_{1})
    \mathcal{W}(z_{1},z_{2})
    F_{L,i}^{\phantom{L,i}+}(z_{2}),
    \label{eq:nonlocal_gluon_helicity}
\end{align}
where a sum over $i=1,2$ is understood.
At finite separation, 
the Schouten identity in Eq.~\eqref{Schouten identity} 
no longer enforces the cancellation of the gluon sector.
Since the chiral projections of $F^{+i}$ select opposite 
\ac{LF} helicities (see Sec.~\ref{sec.:214}),
their difference naturally probes gluon helicity,
in analogy with the quark helicity operator
$\bar{\psi}\gamma^{+}\gamma_{5}\psi$.

In the convention adopted in Eq.~\eqref{eq:GPD_gluon_convention},
the forward matrix element of the nonlocal gluon \ac{POET}
for a nucleon of \ac{LF} helicity $+1/2$ reads%
~\cite{Diehl:2001pm,Diehl:2003ny}
\begin{align}
    \frac{\langle P,+|T_{5g}^{++}(-z/2,z/2)|P,+\rangle}
    {(P^{+})^{2}}
& = 2\int_{-1}^{1}dx\,
    e^{-ixP^{+}z^{-}}\,x\tilde{H}_{g}(x,0,0),
    \label{eq:gluon_helicity_forward_light_ray}
\end{align}
where $z^{+}=0$ and $\boldsymbol{z}_{\perp}=\boldsymbol{0}$.
In the local limit $z^{-}\to 0$, the right-hand side
reduces to twice the second Mellin moment of $\tilde{H}_{g}$
and therefore vanishes by Eq.~\eqref{second_Mellin_moments_gluon},
in agreement with the Schouten identity
in Eq.~\eqref{Schouten identity}.

The gluon helicity contribution to the nucleon spin,
on the other hand, is given by the first Mellin moment
of $\tilde{H}_{g}$ in the forward limit%
~\cite{Mankiewicz:1996zr,Hatta:2011zs},
\begin{align}
    \Delta G
&:= \int_{-1}^{1}dx\,
    \tilde{H}_{g}(x,0,0).
    \label{eq:gluon_helicity_first_moment}
\end{align}
Owing to the explicit factor of $x$ in
Eq.~\eqref{eq:gluon_helicity_forward_light_ray},
extracting $\Delta G$ requires a $1/x$ weight,
which corresponds to a nonlocal operation along
the light ray~\cite{Mankiewicz:1996zr,Hatta:2011zs}
(see Ref.~\cite{Leader:2013jra} for a review).
The vanishing of the local gluon \ac{POET} therefore
places no constraint on $\Delta G$.

\subsection{Parametrization for numerical calculations}
\label{sec:24}

The relations derived so far are model independent. 
For the sole purpose of illustrating the kinematical
features of the spatial distributions,
we adopt a simple multipole parametrization
for the two-flavor singlet combination $q=u+d$,
\begin{align}
    F(t)
    =
    \frac{F(0)}
    {\left(1-t/\Lambda_{F}^{2}\right)^{n_{F}}},
    \label{eq:multipole}
\end{align}
where $n_{F}$ and $\Lambda_{F}$ denote the multipole order and mass, respectively.

For simplicity, we neglect the explicit quark-mass
terms in Eq.~\eqref{EOM_POET_FF},
while retaining the form factor inputs
at finite quark masses.
The independent form factors are then
$F_{1}$, $F_{2}$, $\tilde{A}_{q}$, and $\tilde{B}_{q}$.
We adopt $\tilde{A}_{q}(0)=0.19$,
consistent with a recent lattice-\ac{QCD}
determination in the $\overline{\mathrm{MS}}$ scheme
at $\mu=2~\mathrm{GeV}$~\cite{Bhattacharya:2024wtg}.
For the less constrained $\tilde{B}_{q}(0)$,
we take the illustrative value $0.26$,
guided by earlier lattice-\ac{QCD}
studies~\cite{LHPC:2010jcs,Alexandrou:2011nr}.
The numerical parameters are summarized in Table~\ref{tab:para}.

\begin{table}[bt]
\centering
\setlength{\tabcolsep}{8pt}
\renewcommand{\arraystretch}{1.1}
\scalebox{1.00}{
\begin{tabular}{ccccc}
\hline
$F_{q}$ 
& $F_{1}$ 
& $F_{2}$ 
& $\tilde{A}_{q}$ 
& $\tilde{B}_{q}$ \\
\Xhline{2\arrayrulewidth}
$n_{F}$ 
& $3$ 
& $3$ 
& $3$ 
& $3$ \\
$F(0)$ 
& $3.00$ 
& $-0.37$ 
& $0.19$ 
& $0.26$ \\
$\Lambda_{F}$ [GeV] 
& $1.24$ 
& $1.41$ 
& $1.00$ 
& $1.20$ \\
\hline
\end{tabular}
}
\caption{Parameters used for the multipole parametrization of the vector and POET form factors in the quark sector. Here, $n_{F}$ denotes the multipole power, $F(0)$ the forward value, and $\Lambda_{F}$ the corresponding multipole mass.}
\label{tab:para}
\end{table}

\section{Relativistic spatial distributions}
\label{sec:3}

On an equal-time hypersurface at $x^{0}=\mathrm{constant}$,
spatial distributions are naturally \ac{3D}.
Although \ac{3D} spatial distributions have been extensively investigated~\cite{Panteleeva:2022khw,Epelbaum:2022fjc,Carlson:2022eps,Alharazin:2022xvp,Panteleeva:2023evj},
their interpretation as physical spatial densities remains subtle
from the perspective of the localization of the hadron~\cite{Yennie:1957skg,Kelly:2002if,Burkardt:2000za,Belitsky:2003nz,Miller:2009sg,Jaffe:2020ebz,Chen:2023dxp}.
The quantum phase-space formalism accommodates
hadron localization in the Wigner sense,
allowing one to interpret relativistic spatial distributions
as quasi-densities~\cite{Lorce:2017wkb,Lorce:2018egm,
Lorce:2020onh}.
In particular, their projection onto the transverse plane
provides a continuous interpolation between the \ac{BF} and \ac{IMF} descriptions.

In general, \ac{2D} spatial distributions
can be constructed either \textit{directly},
by Fourier transforming matrix elements evaluated
in the \ac{EF}, or \textit{indirectly},
by integrating the corresponding \ac{3D} distributions
over the longitudinal coordinate.
The equivalence of these two procedures
for local operators such as the vector and axial-vector currents
does not necessarily extend to compound
operators~\cite{Bakker:2004ib}.
For instance, the explicit coordinate dependence
of the \ac{OAM} density
$L^{i}(x)=\epsilon^{ijk}x^{j}T^{0k}(x)$
requires, for its transverse components,
differentiation with respect to the longitudinal
momentum transfer $\Delta^{3}$ prior to setting $\Delta^{3}=0$.
We therefore adopt the indirect construction
for the spatial distributions of chiral \ac{AM},
following Refs.~\cite{Lorce:2025pxt,Lorce:2026gud}.

\subsection{Quantum phase-space formalism}
\label{sec:31}


In the quantum phase-space formalism\footnote{Originally introduced to describe quantum corrections to classical statistical mechanics~\cite{Wigner:1932eb,Hillery:1983ms}, the Wigner phase-space formalism was extended to \ac{QFT}~\cite{Bialynicki-Birula:1991jwl} and later applied to the study of partonic structure in hadrons~\cite{Ji:2003ak,Belitsky:2003nz,Lorce:2011kd}.},
the expectation value of a local operator $O(\bm{x})$
in a hadronic wave-packet state $\ket{\Psi}$
can be expressed as~\cite{Wigner:1932eb,Hillery:1983ms}
\begin{align}
    \mel{\Psi}{O(\bm{x})}{\Psi}
 = \sum_{s^{\prime},s}
    \int \frac{d^{3}P}{(2\pi)^{3}}
    \int d^{3}\mathcal{R}\,
    \rho_{\Psi}^{s^{\prime}s}(\bm{\mathcal{R}},\bm{P})
    \langle O(\bm{x}) \rangle_{\bm{\mathcal{R}},\bm{P}}^{s^{\prime}s}.
\end{align}
The wave-packet dependence is purely encoded in the Wigner distribution $\rho_{\Psi}^{s^{\prime}s}(\bm{\mathcal{R}},\bm{P})$ 
providing a quasi-probabilistic description of the hadron localized at 
the average position $\bm{\mathcal{R}}$ and momentum $\bm{P}$ in the Wigner sense~\cite{Wigner:1932eb}.
The corresponding probabilistic densities in either position or momentum space are recovered 
by integrating over the conjugate variable and summing over the diagonal spin components.
The remaining factor is the wave-packet independent phase-space amplitude,
\begin{align}
    \langle O(\bm{x}) \rangle_{\bm{\mathcal{R}},\bm{P}}^{s^{\prime}s}
& = \int \frac{d^{3}\Delta}{(2\pi)^{3}}\,
    e^{-i\bm{\Delta}\cdot(\bm{x}-\bm{\mathcal{R}})}
    \langle\langle O \rangle\rangle,
&   \langle\langle O \rangle\rangle
&:= \frac{\mel{p^{\prime},s^{\prime}}{O(0)}{p,s}}
    {2\sqrt{p^{\prime0}p^{0}}}.
\label{def:phase-space_amplitude}
\end{align}

The spatial interpretation of the phase-space amplitude is based on the Newton--Wigner localization of the hadron on an \ac{IF} equal-time hypersurface~\cite{Newton:1949cq,Pavsic:2017orp}.
The corresponding position operator is identified with the canonical center $\bm{R}_{c}$~\cite{Pryce:1948pf,Newton:1949cq,Foldy:1949wa}, satisfying
\begin{align}
    [R_{c}^{i},P^{j}]=i\delta^{ij},
    \qquad
    [R_{c}^{i},R_{c}^{j}]=0.
\end{align}
The latter condition allows simultaneous localization in all three spatial dimensions.
In this formalism, the average position $\bm{\mathcal{R}}$ corresponds to the canonical center, such that
$\langle R_{c}^{i}\rangle_{\bm{\mathcal{R}},\bm{P}}^{s^{\prime}s}
=\delta_{s^{\prime}s}\mathcal{R}^{i}$~\cite{Lorce:2018zpf,Lorce:2021gxs}.
We define the position relative to the canonical center 
as $\bm{X}:=\bm{x}-\bm{\mathcal{R}}$.
The translational covariance then gives
\begin{align}
    \langle O(\bm{x}) \rangle_{\bm{\mathcal{R}},\bm{P}}^{s^{\prime}s}
  = \langle O(\bm{X}) \rangle_{\bm{0},\bm{P}}^{s^{\prime}s}.
\end{align}
Consequently, this amplitude can be interpreted as the \ac{3D} 
intrinsic spatial distribution of the operator relative to the canonical center 
at fixed average momentum $\bm{P}$, 
independently of the overall position and wave-packet profile of the hadron.

\subsection{Generic frame}
\label{sec:32}

We consider a \ac{GF} in which the average nucleon momentum is directed along the $z$-axis,
while the momentum transfer is arbitrary~\cite{Lorce:2025pxt,Lorce:2026gud}.
The average four-momentum and four-momentum transfer are parametrized as
\begin{align}
    P^{\mu}
& = (P^{0},\bm{0}_{\perp},P^{3}),
&   \Delta^{\mu}
& = (\Delta^{0},\bm{\Delta}_{\perp},\Delta^{3}).
\end{align}
The equal-mass on-shell conditions $p^{\prime 2}=p^{2}=M_{N}^{2}$ imply
\begin{align}
    P\cdot\Delta
& = 0,
&   P^{2}
& = M_{N}^{2}(1+\tau),
\end{align}
so that the energy transfer
\begin{align}
    \Delta^{0}
& = \frac{P^{3}\Delta^{3}}{P^{0}}
\end{align}
does not generally vanish.
The initial and final energies and momenta are given by
\begin{align}
    p^{\prime 0}
& = P^{0}+\frac{\Delta^{0}}{2},
&   p^{0}
& = P^{0}-\frac{\Delta^{0}}{2}, \notag\\
    \bm{p}^{\prime}
& = \bm{P}+\frac{\bm{\Delta}}{2},
&   \bm{p}
& = \bm{P}-\frac{\bm{\Delta}}{2}.
\end{align}
The \ac{3D} \ac{BF}~\cite{Ernst:1960zza,Sachs:1962zzc} 
and the \ac{EF}~\cite{Lorce:2017wkb} are recovered by imposing 
$P^{3}=0$ and $\Delta^{3}=0$, respectively, in both cases yielding $\Delta^{0}=0$.

\subsubsection{Matrix elements and Wigner rotation angles}
\label{sec:321}

The matrix elements in the \ac{GF} are related to those
in the \ac{3D} \ac{BF} by a longitudinal Lorentz boost $\Lambda$,
under which the initial and final four-momenta transform as
\begin{align}
    p^{\mu}
& = \Lambda^{\mu}_{\phantom{\mu}\nu}p_{\mathrm{BF}}^{\nu},
&   p^{\prime\mu}
& = \Lambda^{\mu}_{\phantom{\mu}\nu}p_{\mathrm{BF}}^{\prime\nu}.
\end{align}
For a local tensor operator $O^{\mu_{1}\cdots\mu_{n}}(0)$ and spin-$j$ states, 
the corresponding matrix elements read
\begin{align}
    \mel{p^{\prime},s^{\prime}}
    {O^{\mu_{1}\cdots\mu_{n}}(0)}{p,s}
& = \sum_{s_{\mathrm{BF}}^{\prime},s_{\mathrm{BF}}}
    D_{s_{\mathrm{BF}}s}^{(j)}(p_{\mathrm{BF}},\Lambda)
    D_{s_{\mathrm{BF}}^{\prime}s^{\prime}}^{*(j)}
    (p_{\mathrm{BF}}^{\prime},\Lambda) 
    \Lambda^{\mu_{1}}_{\phantom{\mu_{1}}\nu_{1}}
    \cdots
    \Lambda^{\mu_{n}}_{\phantom{\mu_{n}}\nu_{n}}
    \mel{p_{\mathrm{BF}}^{\prime},s_{\mathrm{BF}}^{\prime}}
    {O^{\nu_{1}\cdots\nu_{n}}(0)}
    {p_{\mathrm{BF}},s_{\mathrm{BF}}},
    \label{eq:GF_matrix_elements}
\end{align}
where $D^{(j)}$ denotes the Wigner rotation matrix in the spin-$j$ representation,
accounting for the momentum-dependent transformation of the spin basis
under Lorentz transformations~\cite{Leader:2001nas,Polyzou:2012ut}.
It takes the form for canonically polarized spin-$1/2$ targets,
\begin{align}
    D_{ss^{\prime}}^{(1/2)}(p,\Lambda)
  = \cos\frac{\theta}{2}\delta_{ss^{\prime}}
  + i\sin\frac{\theta}{2}
    \frac{(\bm{p}_{\perp}\times\bm{\sigma}_{ss^{\prime}})^{3}}
    {|\bm{p}_{\perp}|},
\end{align}
where $\bm{\sigma}$ is the vector of Pauli matrices.
The Wigner rotation angles $\theta$ and $\theta^{\prime}$ 
generally differ because they depend on the momenta 
of the initial and final states, respectively.

The explicit expressions for the boost parameters and Wigner rotation angles
can be obtained by matching the \ac{BF} and \ac{GF} matrix elements
in Eq.~\eqref{eq:GF_matrix_elements}.
The Lorentz boost parameters are given by
\begin{align}
    \gamma
& = \frac{P^{0}}{P_{\mathrm{BF}}^{0}},
&   \beta
& = \frac{P^{3}}{P^{0}}.
\end{align}
In the \ac{2D} \ac{EF}, where $\Delta^{0}\propto\Delta^{3}=0$,
the two Wigner rotation angles then coincide,
$\theta=\theta^{\prime}$ as follows~\cite{Lorce:2020onh,Chen:2022smg,Chen:2023dxp,Won:2025dgc,Won:2026ljg},
\begin{align}
    \cos{\theta}
& = \frac{P^{0}+M_{N}(1+\tau)}{(P^{0}+M_{N})\sqrt{1+\tau}},
&   \sin{\theta}
& = - \frac{\sqrt{\tau}P^{3}}{(P^{0}+M_{N})\sqrt{1+\tau}}.
    \label{eq:Wigner_EF}
\end{align}
Accordingly, the Wigner angle is purely kinematical and independent
of the operator~\cite{Chen:2022smg,Chen:2023dxp,Won:2025dgc,Won:2026ljg}.
In the \ac{IMF} limit, the Wigner rotation reduces to
the Melosh rotation in the \ac{2D} \ac{BF}~\cite{Chen:2022smg} 
(see Appendix~\ref{appendix:wigner_rotation_angles} for Wigner rotation
angles in the \ac{GF}).

\subsection{Spatial distributions of chiral angular momentum}
\label{sec:33}

Following the phase-space prescription introduced above,
we define the transverse \ac{2D} spatial distribution of the chiral \ac{TAM}
indirectly by integrating the corresponding phase-space amplitude
over the longitudinal coordinate,
\begin{align}
    \tilde{J}^{i}
    (\bm{b}_{\perp},P^{3};s^{\prime},s)
&:= \int dX^{3}\,
    \biggl[
    \frac{1}{2}
    \epsilon^{ijk}
    \langle J_{5}^{0jk}(\bm{X}) \rangle_{\bm{0},\bm{P}}^{s^{\prime}s}
    \biggr] \notag\\
& = \int dX^{3}\,
    \bigl[
    \tilde{L}^{i}(\bm{X},P^{3};s^{\prime},s)
  + \tilde{S}^{i}(\bm{X},P^{3};s^{\prime},s)
    \bigr],    
\end{align}
where $\bm{b}_{\perp}=\bm{X}_{\perp}=\bm{x}_{\perp}-\bm{\mathcal{R}}_{\perp}$ denotes the impact parameter vector measured relative to the center of the system.
The corresponding \ac{3D} spatial distributions of the chiral \ac{OAM}
and chiral intrinsic spin above are given by
\begin{align}
    \tilde{L}^{i}(\bm{X},P^{3};s^{\prime},s)
& = \epsilon^{ijk}
    \mathcal{R}^{j}
    \langle T_{5}^{0k}(\bm{X}) \rangle_{\bm{0},\bm{P}}^{s^{\prime}s}
  + \epsilon^{ijk}
    \int \frac{d^{3}\Delta}{(2\pi)^{3}}\,
    e^{-i\bm{\Delta}\cdot\bm{X}}
    \Bigl(
  - i \frac{\partial}
    {\partial \Delta^{j}}
    \langle\langle T_{5}^{0k} \rangle\rangle
    \Bigr),  \\
    \tilde{S}^{i}(\bm{X},P^{3};s^{\prime},s)
& = \frac{1}{2}
    \int \frac{d^{3}\Delta}{(2\pi)^{3}}\,
    e^{-i\bm{\Delta}\cdot\bm{X}}
    \langle\langle \bar{\psi}\gamma^{i}\psi \rangle\rangle.
\end{align}
As in the case of the ordinary \ac{OAM}~\cite{Lorce:2021gxs,Lorce:2026gud},
the chiral \ac{OAM} distribution decomposes into external and internal contributions
associated with the motion of the canonical center and the relative motion about it, respectively.
We choose the canonical center as both the pivot 
and the origin of the coordinate system, $\bm{\mathcal{R}}=\bm{0}$, 
thereby eliminating the external contribution.
For general discussions of the dependence of relativistic \ac{AM}
on the choice of reference point or position operator,
see Refs.~\cite{Caban:2013ofa,Lorce:2018zpf,Lorce:2021gxs}.
In contrast, the chiral intrinsic spin is independent of the choice of pivot by definition,
and its spatial distribution is simply one half of that of the spatial components
of the vector current~\cite{Lorce:2020onh,Chen:2022smg,Chen:2023dxp}.

\subsubsection{Longitudinal components}
\label{sec:331}

The longitudinal component of the chiral \ac{AM} spatial distribution in the transverse plane 
is given by
\begin{align}
    \tilde{J}^{3}
    (\bm{b}_{\perp},P^{3};s^{\prime},s)
& = \delta_{s^{\prime}s}
    \tilde{J}_{0}^{L}(b,P^{3})
  + \epsilon_{\perp}^{ij}
    \sigma_{s^{\prime}s}^{i}
    \mathcal{X}_{1}^{j}(\phi_{\bm{b}})
    \tilde{J}_{1}^{L}(b,P^{3}),
\label{chiral_longitudinal_TAM_multipole}
\end{align}
where the radial profiles of the longitudinal chiral \ac{TAM} satisfy
$\tilde{J}_{n}^{L}(b,P^{3})=\tilde{L}_{n}^{L}(b,P^{3})+\tilde{S}_{n}^{L}(b,P^{3})$
for $n=0,1$.
For a transverse vector $\bm{v}_{\perp}$ with $v=|\bm{v}_{\perp}|$,
we defined the irreducible multipole tensors 
$\mathcal{X}_{1}^{i}(\phi_{\bm{v}}):= v_{\perp}^{i}/v,$ and $\mathcal{X}_{0}:= 1$.
The longitudinal component consists of a spin-independent monopole and a spin-dependent dipole. 
This structure closely resembles that encountered in the electromagnetic~\cite{Lorce:2020onh,Chen:2022smg,Kim:2021kum} 
and longitudinal \ac{EMT} distributions~\cite{Won:2026ljg} in the transverse plane.

The monopole and dipole contributions here are obtained as 
\begin{align}
    \tilde{J}_{0}^{L}(b,P^{3})
& = \int
    \frac{d^{2}\Delta_{\perp}}{(2\pi)^{2}}  \,
    e^{-i\bm{\Delta}_{\perp}\cdot\bm{b}_{\perp}}
    \tilde{J}_{0}^{L}(t,P^{3}), \notag\\
    \tilde{J}_{1}^{L}(b,P^{3})
& = - \frac{1}{2M_{N}}
    \frac{d}{db}
    \int
    \frac{d^{2}\Delta_{\perp}}{(2\pi)^{2}}  \,
    e^{-i\bm{\Delta}_{\perp}\cdot\bm{b}_{\perp}}
    \tilde{J}_{1}^{L}(t,P^{3}).
\label{def:longitudinal_chiral_TAM_multipole_radial_profile}
\end{align}
The corresponding monopole amplitudes
$\tilde{J}_{0}^{L}(t,P^{3})=\tilde{L}_{0}^{L}(t,P^{3})+\tilde{S}_{0}^{L}(t,P^{3})$ 
are 
\begin{align}
    \tilde{L}_{0}^{L}
    (t,P^{3})
& = 4M_{N}^{2}
    \frac{d}{dt}
    \biggl(
    \frac{\sin{\theta}}{\sqrt{\tau}}
    \tau
    \Bigl\{
    \tilde{J}_{0}(t)
  - \tilde{S}_{0}(t)
  - \frac{\tau}{2}
    \bigl[
    \tilde{J}_{2}(t)
  - \tilde{S}_{2}(t)
    \bigr]
    \Bigr\}
  + \beta 
    \cos{\theta} 
    \tau
    \tilde{D}_{1}(t)
    \biggr), \notag\\
    \tilde{S}_{0}^{L}
    (t,P^{3})
& = \frac{M_{N}}{2P^{0}}
    \gamma
    \Bigl[
    \beta \cos{\theta} 
    G_{E}(t)
  - \frac{\sin{\theta}}{\sqrt{\tau}}
    \tau
    G_{M}(t)
    \Bigr], 
\label{IF_monopole}
\end{align}
while its dipole amplitudes $\tilde{J}_{1}^{L}(t,P^{3})=\tilde{L}_{1}^{L}(t,P^{3})+\tilde{S}_{1}^{L}(t,P^{3})$  read
\begin{align}
    \tilde{L}_{1}^{L}
    (t,P^{3})
& = 
  - \sin^{2}{\frac{\theta}{2}}
    \frac{1}{\tau}
    \bigl[
    \tilde{J}_{0}(t)
  - \tilde{S}_{0}(t)
    \bigr]
  - \frac{1}{2}
    \cos^{2}{\frac{\theta}{2}}
    \bigl[
    \tilde{J}_{2}(t)
  - \tilde{S}_{2}(t)
    \bigr]
  - \frac{\beta}{2}
    \frac{\sin{\theta}}{\sqrt{\tau}}
    \tilde{D}_{1}(t)
    \notag\\
& - 4M_{N}^{2}
    \frac{d}{dt}
    \biggl(
    \cos{\theta}
    \Bigl\{
    \tilde{J}_{0}(t)
  - \tilde{S}_{0}(t)
  - \frac{\tau}{2}
    \bigl[
    \tilde{J}_{2}(t)
  - \tilde{S}_{2}(t)
    \bigr]
    \Bigr\}
  - \beta 
    \frac{\sin{\theta}}{\sqrt{\tau}}
    \tau
    \tilde{D}_{1}(t)
    \biggr), \notag\\
    \tilde{S}_{1}^{L}
    (t,P^{3})
& = \frac{M_{N}}{2P^{0}}
    \gamma
    \Bigl[
    \beta \frac{\sin{\theta}}{\sqrt{\tau}}
    G_{E}(t)
  + \cos{\theta} 
    G_{M}(t)
    \Bigr].
\label{IF_dipole}
\end{align}

\begin{figure}[htb!]
  \centering
  \textbf{Longitudinal chiral angular momentum distributions}
  \vspace{0.5cm}

  \manuscriptgraphic[width=1.0\textwidth]{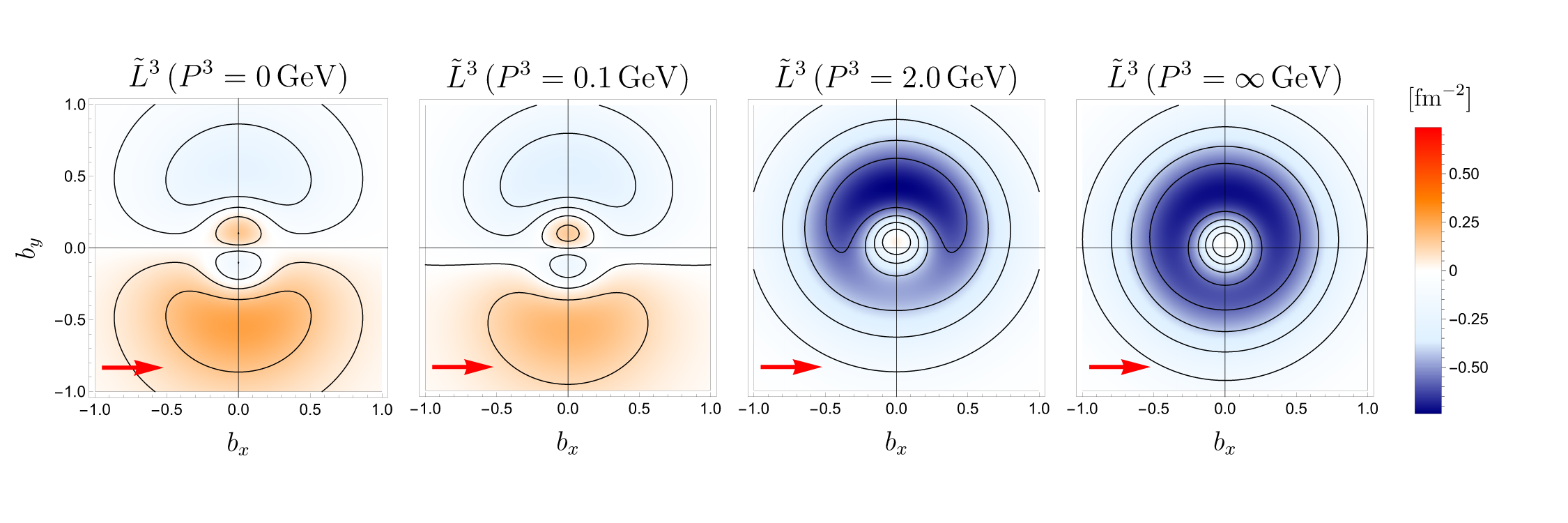}

  \IfFileExists{PSPIN3Total.pdf}{\vspace{-1.25cm}}{\vspace{0.25cm}}

  \manuscriptgraphic[width=1.0\textwidth]{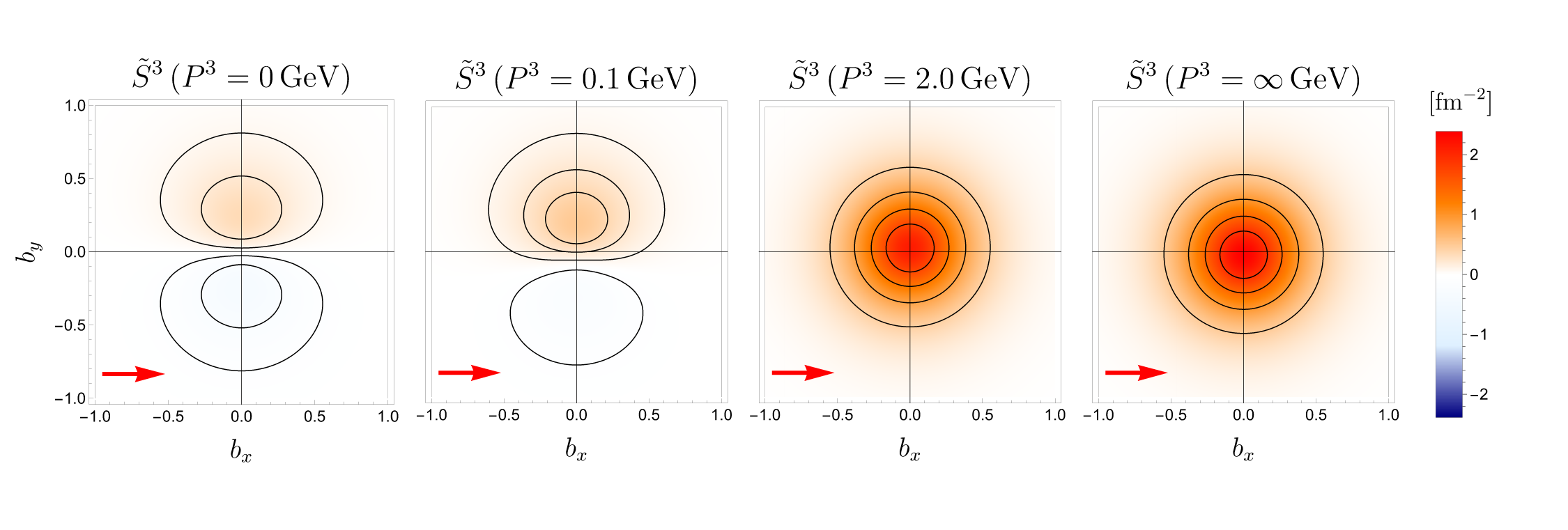}

  \IfFileExists{PTAM3Total.pdf}{\vspace{-1.25cm}}{\vspace{0.25cm}}

  \manuscriptgraphic[width=1.0\textwidth]{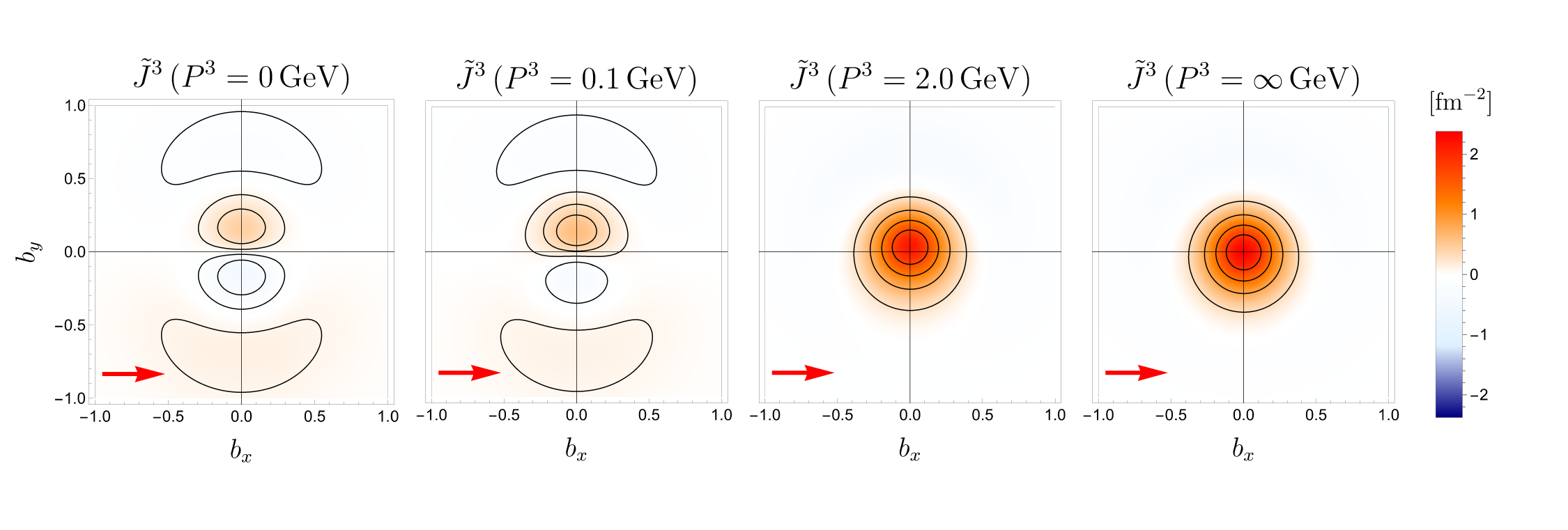}

  \caption{
    Spatial distributions of the longitudinal chiral OAM (top row),
    chiral intrinsic spin (middle row), and chiral TAM (bottom row)
    in the transverse plane.
    From left to right, the columns correspond to the BF,
    two finite momenta in order of increasing $P^{3}$, and the IMF.
    The red arrow indicates the nucleon polarization along the $x$-axis.
    For the quark form factors,
    we employ the parametrizations given in Table~\ref{tab:para},
    while the gluon contributions vanish as a consequence of
    Eq.~\eqref{gluon_POET_FF_sum_rule}.
  }
  \label{fig:longitudinal}
\end{figure}

In the \ac{BF} limit, i.e., $P^{3}=0$,
the longitudinal multipole amplitudes reduce to
\begin{alignat}{3}
    \tilde{L}_{0}^{L}(t,0)
& = 0,
&\qquad
    \tilde{L}_{1}^{L}(t,0)
& = -4M_{N}^{2}
    \frac{d}{dt}
    \Bigl\{
    \tilde{J}_{0}(t)
  - \tilde{S}_{0}(t)
  - \frac{\tau}{2}
     \bigl[
    \tilde{J}_{2}(t)
  - \tilde{S}_{2}(t)
    \bigr]
    \Bigr\}
  - \frac{1}{2}
    \bigl[
    \tilde{J}_{2}(t)
  - \tilde{S}_{2}(t)
    \bigr], \notag\\
    \tilde{S}_{0}^{L}(t,0)
& = 0,
&\qquad
    \tilde{S}_{1}^{L}(t,0)
& = \frac{1}{2\sqrt{1+\tau}}
   G_{M}(t).
\label{IF_BF}
\end{alignat}
Since both monopole amplitudes vanish in Eq.~\eqref{IF_BF},
the longitudinal chiral \ac{OAM}, intrinsic spin, and \ac{TAM} distributions
are purely dipolar in the transverse plane (first column of Figure~\ref{fig:longitudinal}).
For a nucleon transversely polarized along the positive $x$-axis, 
the angular factor in Eq.~\eqref{chiral_longitudinal_TAM_multipole} reduces to $b_{y}/b$.
Those distributions at $(b_{x},b_{y})$ and $(b_{x},-b_{y})$ therefore have
equal magnitudes and opposite signs in all three rows.

Longitudinal boost effects give rise to spin-independent monopoles
through the terms proportional 
to $\beta\cos{\theta}$ and $\sin{\theta}/\sqrt{\tau}$
in Eq.~\eqref{IF_monopole}.
These also modify the dipole amplitudes in Eq.~\eqref{IF_dipole}.
For instance, the intrinsic spin dipole acquires a term proportional to
$\beta\sin{\theta}\,G_{E}(t)/\sqrt{\tau}$, 
while the magnetic contribution is weighted by $\cos{\theta}$.
In the second and third columns of Figure~\ref{fig:longitudinal},
the induced monopole breaks the dipolar forms relative to the $b_{x}$-axis.

In the \ac{IMF} limit, i.e., $P^{3}\to\infty$, we have
$\beta\to 1$, $\cos{\theta}\to 1/\sqrt{1+\tau}$,
and $\sin{\theta}/\sqrt{\tau}\to-1/\sqrt{1+\tau}$.
The amplitudes become
\begin{alignat}{3}
    \tilde{L}_{0}^{L}(t,\infty)
& = \frac{d}{dt}
    \Bigl\{
    \frac{t}{2}
    \bigl[
    \tilde{A}(t)
  + \tilde{C}(t)
    \bigr]
    \Bigr\},
&\qquad
    \tilde{L}_{1}^{L}(t,\infty)
& = \frac{1}{4}
    \bigl[
    \tilde{B}(t)
  + \tilde{D}(t)
    \bigr]
  - 4M_{N}^{2}
    \frac{d}{dt}
    \Bigl\{
    \frac{1}{2}
    \bigl[
    \tilde{A}(t)
  + \tilde{C}(t)
    \bigr]
  - \tilde{F}(t)
    \Bigr\}, \notag\\
    \tilde{S}_{0}^{L}(t,\infty)
& = \frac{1}{2}
    F_{1}(t), 
&\qquad
    \tilde{S}_{1}^{L}(t,\infty)
& = \frac{1}{2}
    F_{2}(t).
\label{IF_longitudinal_IMF}
\end{alignat}
The last column of Figure~\ref{fig:longitudinal} shows the superposition
of the monopole and dipole terms in Eq.~\eqref{IF_longitudinal_IMF}.
For a nucleon transversely polarized along the $x$-axis,
the monopole dominates both the orbital and intrinsic spin contributions
to the longitudinal chiral \ac{TAM} distribution in the transverse plane.
The longitudinal chiral \ac{OAM}, chiral intrinsic spin, 
and chiral \ac{TAM} distributions depend on $P^{3}$, 
whereas those of the ordinary \ac{AM} for a longitudinally polarized nucleon
are independent of $P^{3}$~\cite{Lorce:2017wkb}.
This independence follows because 
the transverse momentum distribution underlying ordinary \ac{OAM} and 
the longitudinal axial-vector current distribution underlying ordinary intrinsic spin 
are both invariant under longitudinal boosts~\cite{Won:2026ljg}.

Integrating over the transverse plane eliminates 
the dipole contribution by angular symmetry, 
so that only the forward value of the monopole amplitude survives
\begin{align}
    \tilde{J}^{3}(P^{3};s^{\prime},s)
& := \int d^{2}b_{\perp}\,
    \tilde{J}^{3}(\bm{b}_{\perp},P^{3};s^{\prime},s) \notag\\
& = \tilde{L}^{3}(P^{3};s^{\prime},s)
  + \tilde{S}^{3}(P^{3};s^{\prime},s),
\end{align}
where the corresponding orbital and intrinsic spin contributions
are given by
\begin{align}
    \tilde{L}^{3}
    (P^{3};s^{\prime},s)
& = \delta_{s^{\prime}s}
    \frac{P^{3}}{2(E_{P}+M_{N})}
    \Bigl[
    \tilde{A}(0)
  + \tilde{C}(0)
  + \frac{M_{N}}{E_{P}}
    2\tilde{F}(0)
    \Bigr], \notag\\
    \tilde{S}^{3}
    (P^{3};s^{\prime},s)
& = \delta_{s^{\prime}s}
    \frac{P^{3}}{2E_{P}}
    F_{1}(0),
\end{align}
with $E_{P}:=\sqrt{M_{N}^{2}+|\bm{P}|^{2}}$.
These moments are independent of the nucleon spin polarization, 
in contrast to the ordinary longitudinal \ac{OAM} and intrinsic spin~\cite{Lorce:2017wkb}. 
The longitudinal chiral \ac{OAM} measures the difference 
between the right- and left-handed quark contributions 
to the longitudinal \ac{OAM}. 
The longitudinal chiral intrinsic spin, in turn, measures half the sum of their contributions 
to the longitudinal vector current.
Using the form factor relations in Eq.~\eqref{EOM_POET_FF},
we obtain for the longitudinal chiral \ac{TAM}
\begin{align}
    \tilde{J}^{3}
    (P^{3};s^{\prime},s)
& = \delta_{s^{\prime}s}
    \biggl[
    \frac{P^{3}}{2(E_{P}+M_{N})}
    \tilde{A}(0) 
  + \frac{m}{2M_{N}}
    \biggl\{
    \frac{M_{N}P^{3}}{E_{P}(E_{P}+M_{N})}
    H_{T}(0)
  + \frac{P^{3}}{E_{P}}
    \bigl[
    E_{T}(0)
  + 2\tilde{H}_{T}(0)
    \bigr]  
    \biggr\}
    \biggr],
\end{align}
where the vector charge contributions cancel exactly
between the orbital and spin terms.
Remarkably, the longitudinal chiral \ac{TAM} receives
mass-suppressed contributions 
from the quark tensor $H_{T}(0)$ and anomalous tensor $E_{T}(0)+2\tilde{H}_{T}(0)$ charges~\cite{Diehl:2001pm,Lorce:2014mxa}.
Only the anomalous tensor charge survives in the \ac{IMF},
as the Wigner rotation factor $\lim_{t\to0}-\sin{\theta}/(\gamma\sqrt{\tau})=\frac{M_{N}P^{3}}{E_{P}(E_{P}+M_{N})}$
multiplying the tensor charge vanishes.

In the \ac{BF}, 
the vanishing of both moments implies that right- and left-handed quarks contribute equally to the longitudinal \ac{OAM}, 
whereas their contributions to the longitudinal vector current cancel exactly.
In contrast, in the \ac{IMF} limit, the corresponding sum rules reduce to
\begin{align}
    \tilde{L}^{3}(\infty;s^{\prime},s)
& = \frac{1}{2}
    \delta_{s^{\prime}s}
    \bigl[
    \tilde{A}(0)
  + \tilde{C}(0)
    \bigr], 
&   \tilde{S}^{3}(\infty;s^{\prime},s)
& = \frac{1}{2}
    \delta_{s^{\prime}s}
    F_{1}(0),
\end{align}
and hence
\begin{align}
    \tilde{J}^{3}
    (\infty;s^{\prime},s)
& = \delta_{s^{\prime}s}
    \biggl\{
    \frac{1}{2}
    \tilde{A}(0)
  + \frac{m}{2M_{N}}
    \bigl[
    E_{T}(0)
  + 2\tilde{H}_{T}(0)
    \bigr] 
    \biggr\} .
\end{align}
Interestingly, 
these expressions reproduce the longitudinal \ac{LF} spin-orbit sum rules~\cite{Lorce:2014mxa}.
In the \ac{IMF}, canonical spin and \ac{LF} helicity coincide
since the Wigner rotation reduces to the \ac{BF} Melosh rotation~\cite{Chen:2022smg,Chen:2023dxp,Won:2025dgc,Won:2026ljg}.

In the chiral limit, the longitudinal chiral \ac{TAM}
in the \ac{IMF} is entirely determined by
the chiral momentum asymmetry $\tilde{A}_{q}(0)$,
which measures the difference between the right-
and left-handed quark contributions
to the longitudinal \ac{LF} momentum inside the nucleon.
The longitudinal chiral \ac{TAM} sum rule takes a particularly
simple form compared with the ordinary quark
\ac{TAM} sum rule~\cite{Ji:1996ek},
which additionally involves the gravitomagnetic
form factor (see Ref.~\cite{Lorce:2014mxa} for a detailed discussion).

\subsubsection{Transverse components}
\label{sec:332}

For the transverse components of the chiral \ac{AM}, 
we obtain the following spatial distribution in the transverse plane
\begin{align}
    \tilde{J}_{\perp}^{i}
    (\bm{b}_{\perp},P^{3};s^{\prime},s)
& = - \sigma_{s^{\prime}s}^{3}
    \epsilon_{\perp}^{ij}
    \mathcal{X}_{1}^{j}(\phi_{\bm{b}})
    \tilde{J}_{1}^{T}(b,P^{3}),
\label{chiral_transverse_TAM_multipole}
\end{align}
where 
$\tilde{J}_{\perp}^{i} (\bm{b}_{\perp},P^{3};s^{\prime},s)
=\tilde{L}_{\perp}^{i} (\bm{b}_{\perp},P^{3};s^{\prime},s)+\tilde{S}_{\perp}^{i} (\bm{b}_{\perp},P^{3};s^{\prime},s)$.
The distribution is purely dipolar and proportional to the longitudinal 
component of the nucleon polarization.
The same dipolar structure appears 
in the transverse components of the electromagnetic current~\cite{Kim:2021kum,Chen:2022smg} 
and the \ac{EMT}~\cite{Won:2026ljg}.

Analogously to the longitudinal component, 
the dipole radial profile is given by
\begin{align}
    \tilde{J}_{1}^{T}(b,P^{3})
& = - \frac{1}{2M_{N}}
    \frac{d}{db}
    \int
    \frac{d^{2}\Delta_{\perp}}{(2\pi)^{2}}  \,
    e^{-i\bm{\Delta}_{\perp}\cdot\bm{b}_{\perp}}
    \tilde{J}_{1}^{T}(t,P^{3}),
\label{def:transverse_chiral_TAM_multipole_radial_profile}
\end{align}
where the transverse multipole amplitudes 
$\tilde{J}_{1}^{T}(t,P^{3})  =   \tilde{L}_{1}^{T}(t,P^{3}) + \tilde{S}_{1}^{T}(t,P^{3})$ 
are 
\begin{align}
   \tilde{L}_{1}^{T}
   (t,P^{3})
& = \frac{1}{\gamma}
   \sin^{2}{\frac{\theta}{2}}
   \frac{1}{\tau}
   \bigl[
   \tilde{J}_{0}(t)
 - \tilde{S}_{0}(t)
   \bigr]
 - \frac{1}{2\gamma}
   \cos^{2}{\frac{\theta}{2}}
   \bigl[
   \tilde{J}_{2}(t)
 - \tilde{S}_{2}(t)
   \bigr]\notag\\
&- 4M_{N}^{2}
   \frac{d}{dt}
   \Bigl\{
   \gamma
   (1+\beta^{2})
   \Bigl[
   \tilde{J}_{0}(t)
 - \frac{\tau}{2}
   \tilde{J}_{2}(t)
   \Bigr]
 - \gamma
   (1-\beta^{2})
   \Bigl[
   \tilde{S}_{0}(t)
 - \frac{\tau}{2}
   \tilde{S}_{2}(t)
   \Bigr]
   \Bigr\},
   \notag\\
   \tilde{S}_{1}^{T}
   (t,P^{3})
& = \frac{M_{N}}{2P^{0}}
   G_{M}(t).
\end{align}

\begin{figure}[htb!]
  \centering
  \textbf{Transverse chiral angular momentum distributions}
  \vspace{0.5cm}

  \manuscriptgraphic[width=1.0\textwidth]{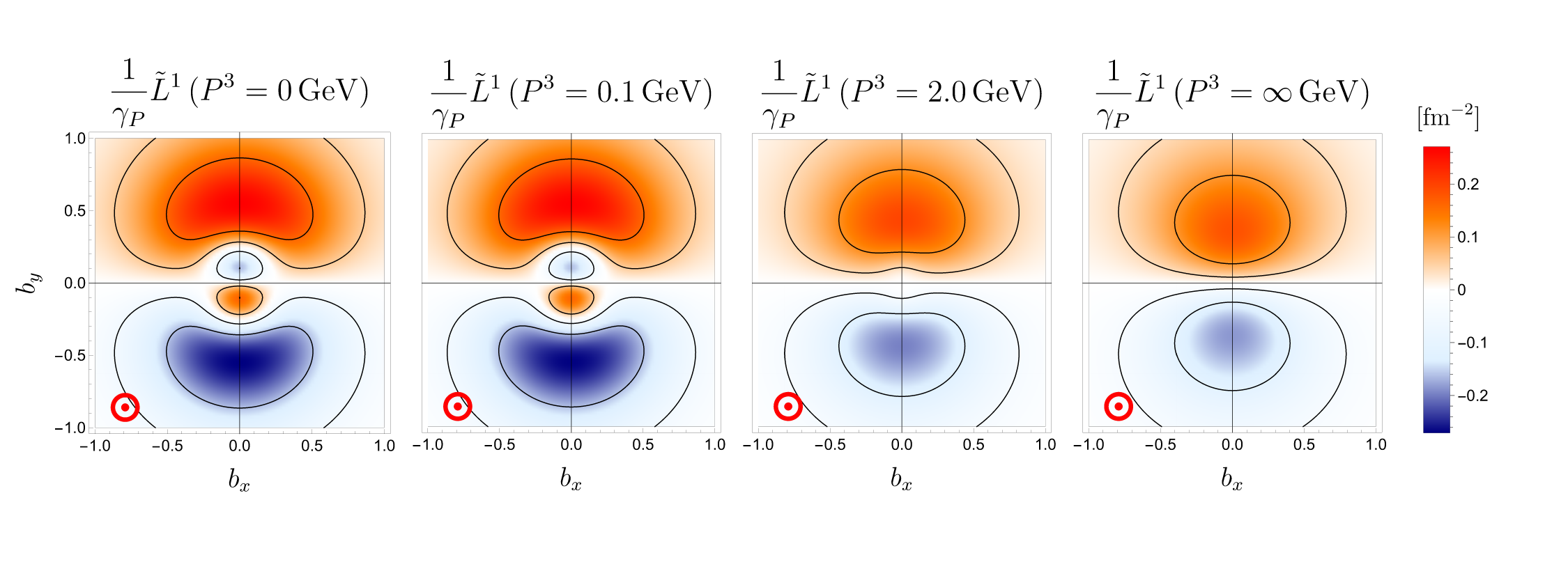}

  \IfFileExists{PSPIN1Total.pdf}{\vspace{-1.25cm}}{\vspace{0.25cm}}

  \manuscriptgraphic[width=1.0\textwidth]{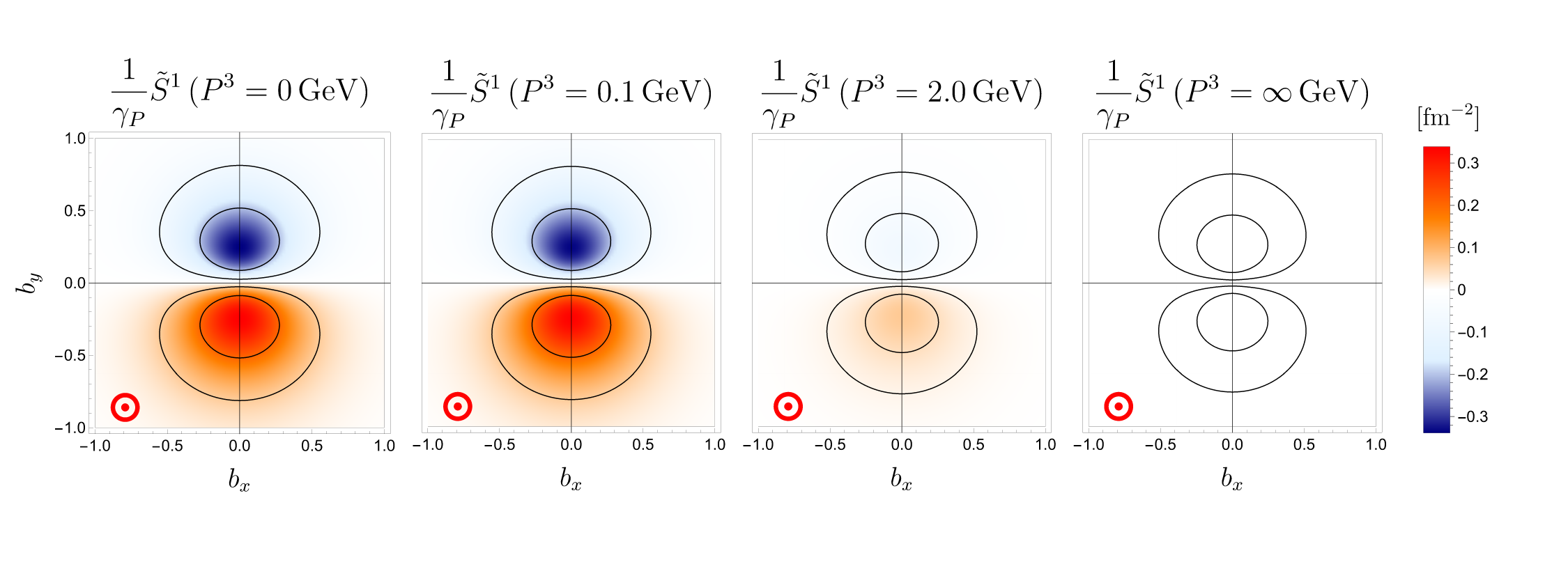}

  \IfFileExists{PTAM1Total.pdf}{\vspace{-1.25cm}}{\vspace{0.25cm}}

  \manuscriptgraphic[width=1.0\textwidth]{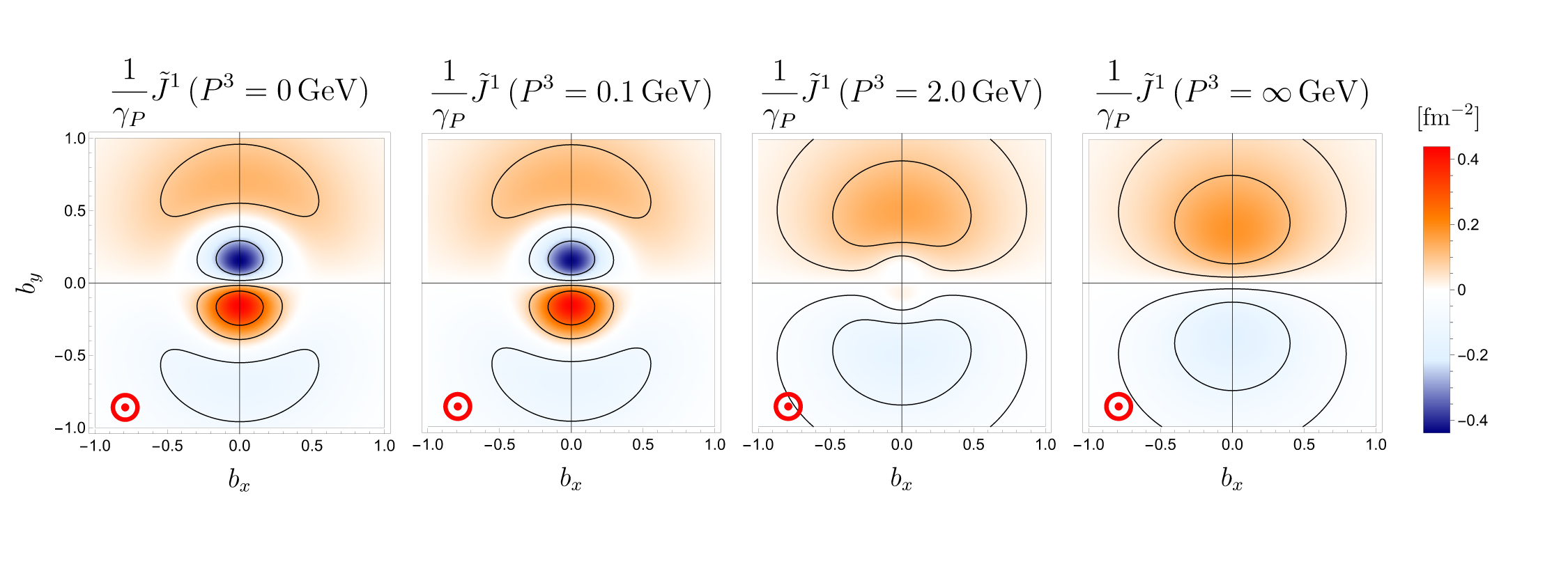}

  \caption{
    Spatial distributions of the $x$ components 
    of the chiral OAM (top row),
    chiral intrinsic spin (middle row), and chiral TAM (bottom row)
    in the transverse plane, each divided by $\gamma_{P}=E_{P}/M_{N}$.
    From left to right, the columns correspond to the BF,
    two finite momenta in order of increasing $P^{3}$, and the IMF.
    The red symbol indicates the longitudinal polarization of the nucleon.
    For the quark form factors,
    we employ the parametrizations given in Table~\ref{tab:para},
    while the gluon contributions vanish as a consequence of
    Eq.~\eqref{gluon_POET_FF_sum_rule}.
  }
  \label{fig:transverse}
\end{figure}

In the \ac{BF}, these amplitudes become
\begin{align}
   \tilde{L}_{1}^{T}(t,0)
& = -4M_{N}^{2}
   \frac{d}{dt}
   \Bigl\{
   \tilde{J}_{0}(t)
 - \tilde{S}_{0}(t)
 - \frac{\tau}{2}
   \bigl[
   \tilde{J}_{2}(t)
 - \tilde{S}_{2}(t)
   \bigr]
   \Bigr\}
 - \frac{1}{2}
   \bigl[
   \tilde{J}_{2}(t)
 - \tilde{S}_{2}(t)
   \bigr],
   \notag\\
   \tilde{S}_{1}^{T}(t,0)
& = \frac{1}{2\sqrt{1+\tau}}
   G_{M}(t).
\end{align}
Comparison with Eq.~\eqref{IF_BF} shows that the transverse and longitudinal
dipole amplitudes coincide in this frame,
\begin{align}
   \tilde{L}_{1}^{T}(t,0)
&= \tilde{L}_{1}^{L}(t,0),
&  \tilde{S}_{1}^{T}(t,0)
&= \tilde{S}_{1}^{L}(t,0).
\end{align}
For the polarizations shown 
in the first columns of Figures~\ref{fig:longitudinal} and~\ref{fig:transverse},
the two dipoles in each row have identical radial profiles and opposite angular factors.
This contrasts with ordinary \ac{AM}, 
for which the projection of the \ac{3D} quadrupole 
onto the transverse plane contributes differently 
to the longitudinal and transverse monopole amplitudes~\cite{Lorce:2017wkb,Lorce:2025pxt}.

Expanding the transverse dipole amplitudes at fixed $t$
as $P^{3}\to\infty$, we find
\begin{align}
    \tilde{L}_{1}^{T}(t,P^{3})
& = -4M_{N}P^{3}
    \frac{d}{dt}
    \tilde{A}(t)
  + \mathcal{O}
    [(P^{3})^{-1}],
&   \tilde{S}_{1}^{T}(t,P^{3})
& = \frac{M_{N}}{2P^{3}}
    G_{M}(t)
  + \mathcal{O}
    [(P^{3})^{-3}].
\label{IF_transerse_IMF}
\end{align}
The orbital amplitude grows linearly with $P^{3}$,
whereas the intrinsic spin amplitude falls as $1/P^{3}$.
Dividing by $\gamma_{P}=E_{P}/M_{N}$, as in Figure~\ref{fig:transverse},
we obtain
\begin{align}
   \lim_{P^{3}\to\infty}
   \frac{1}{\gamma_{P}}
   \tilde{L}_{1}^{T}(t,P^{3})
& =
   - 4M_{N}^{2}
   \frac{d}{dt}
   \tilde{A}(t),
&  \lim_{P^{3}\to\infty}
   \frac{1}{\gamma_{P}}
   \tilde{S}_{1}^{T}(t,P^{3})
& = 0,
\label{IF_transerse_IMF_rescaled}
\end{align}
and hence
\begin{align}
   \lim_{P^{3}\to\infty}
   \frac{1}{\gamma_{P}}
   \tilde{J}_{1}^{T}(t,P^{3})
& =
   -4M_{N}^{2}
   \frac{d}{dt}
   \tilde{A}(t).
\end{align}
The last column of Figure~\ref{fig:transverse} illustrates this limit.
After rescaling, the intrinsic spin contribution falls as $(1/P^{3})^{2}$
and vanishes in the \ac{IMF} (middle row).
The chiral \ac{TAM} distribution (bottom row) then coincides point by point
with the chiral \ac{OAM} distribution (top row).
The surviving dipole is entirely orbital, with a radial profile determined by
$d\tilde{A}(t)/dt$.

Analogously to the previous case, 
we obtain trivial moments by integrating over the transverse plane 
although the local chiral \ac{OAM} and intrinsic spin distributions are nonvanishing for arbitrary $P^{3}$ 
\begin{align}
    \tilde{L}_{\perp}^{i}
    (P^{3};s^{\prime},s)
&:= \int d^{2}b_{\perp}\,
    \tilde{L}_{\perp}^{i}
    (\bm{b}_{\perp},P^{3};s^{\prime},s)
  = 0,\notag\\
    \tilde{S}_{\perp}^{i}
    (P^{3};s^{\prime},s)
&:= \int d^{2}b_{\perp}\,
    \tilde{S}_{\perp}^{i}
    (\bm{b}_{\perp},P^{3};s^{\prime},s)
  = 0,
\end{align}
and thus $\tilde{J}_{\perp}^{i}(P^{3};s^{\prime},s) = \tilde{L}_{\perp}^{i} (P^{3};s^{\prime},s) + \tilde{S}_{\perp}^{i} (P^{3};s^{\prime},s) = 0$.

\subsection{Spatial distributions in the light-front formalism}
\label{sec:34}

The \ac{LF} dynamics is formulated on a light-like hypersurface
$x^{+}=\mathrm{constant}$ rather than on the conventional
equal-time hypersurface $x^{0}=\mathrm{constant}$~\cite{Dirac:1949cp,Kogut:1969xa}
(see Ref.~\cite{Brodsky:1997de} for a review).
The kinematical nature of transverse boosts makes this formalism
particularly suitable for investigating the intrinsic transverse
structure of hadrons.
The difficulty in providing a probabilistic interpretation of
\ac{3D} spatial distributions due to relativistic recoil
corrections can be circumvented by considering \ac{2D} \ac{LF} distributions 
for certain operators (``good'' components)~\cite{Kelly:2002if,Miller:2010nz,Miller:2018ybm,Jaffe:2020ebz,Freese:2022fat}, 
in which the Galilean symmetry is preserved in the transverse plane~\cite{Bouchiat:1971mj,Soper:1976jc,Burkardt:2000za,Lorce:2018egm}.
Prominent examples include impact-parameter-dependent parton
distributions~\cite{Burkardt:2000za,Burkardt:2002hr},
electromagnetic distributions~\cite{Miller:2007uy,Carlson:2007xd,Miller:2010nz,Freese:2021mzg,Kim:2021kum,Chen:2022smg,Hong:2023tkv,Chen:2023dxp},
axial-vector distributions~\cite{Chen:2022odn,Chen:2024oxx},
\ac{AM} distributions~\cite{Adhikari:2016dir,Lorce:2017wkb,Lorce:2026gud},
and \ac{EMT} distributions~\cite{Abidin:2008sb,Lorce:2018egm,Freese:2021czn,Freese:2021qtb,Kim:2021jjf,Freese:2022yur}.

In analogy with Eq.~\eqref{def:phase-space_amplitude},
the phase-space amplitude in the \ac{LF} formalism
can be expressed as
\begin{align}
    \langle O(\bar{\bm{x}}) \rangle_{
    \bar{\bm{\mathcal{R}}}_{n},\bar{\bm{P}}}^{\lambda^{\prime}\lambda}
& = \int \frac{d\Delta^{+}d^{2}\Delta_{\perp}}{(2\pi)^{3}}\,
    e^{i\bm{\bar{\Delta}}\cdot(\bm{\bar{x}}-\bm{\bar{\mathcal{R}}}_{n})}
    \langle\langle O\rangle\rangle_{n},
&   \langle\langle O\rangle\rangle_{n}
& = \frac{\mel{p^{\prime},\lambda^{\prime}}{O(0)}{p,\lambda}}
    {2\sqrt{p^{\prime+}p^{+}}},
\label{def:LF_phase-space_amplitude}
\end{align}
where $\lambda$ and $\lambda^{\prime}$ denote the \ac{LF}
helicities of the initial and final states, respectively.
In the \ac{LF} formalism, the natural reference point is
the center of \ac{LF} momentum~\cite{Lorce:2018zpf}.
Although the components of the corresponding position operator formally commute, 
i.e., $[\bm{\bar{\mathcal{R}}}_{n},\bm{\bar{\mathcal{R}}}_{n}]=0$,
the positivity of the longitudinal \ac{LF} momentum 
precludes the orthogonality required of \ac{LF} longitudinal position eigenstates, 
i.e., $\langle y^{-}|x^{-}\rangle\neq\delta(x^{-}-y^{-})$~\cite{Leutwyler:1977vy,Ilderton:2013dba}.
We therefore employ the \ac{3D} \ac{LF} phase-space amplitude
as an intermediate step in constructing \ac{2D} \ac{LF} distributions,
without attributing a \ac{3D} spatial interpretation to it.

As in the \ac{IF} formalism, 
we obtain the \ac{2D} chiral \ac{AM} distributions 
by integrating the \ac{3D} \ac{LF} phase-space amplitude 
over the longitudinal coordinate $Y^{-}:=x^{-}-\mathcal{R}_{n}^{-}$,
\begin{align}
    \tilde{\mathcal{J}}^{+}
    (\bm{b}_{\perp},P^{+};\lambda^{\prime},\lambda) 
&:= \int dY^{-}\,
    \frac{1}{2}
    \epsilon_{\perp}^{ij}
    \langle 
    J_{5}^{+ij}
    (\bar{\bm{Y}}) 
    \rangle_{\bar{\bm{0}},\bar{\bm{P}}}^{\lambda^{\prime}\lambda} \notag\\
& = \int dY^{-}\,
    \biggl[
    \tilde{\mathcal{L}}^{+}
    (\bar{\bm{Y}},P^{+};\lambda^{\prime},\lambda) 
  + \tilde{\mathcal{S}}^{+}
    (\bar{\bm{Y}},P^{+};\lambda^{\prime},\lambda) 
    \biggr],  \\
    \tilde{\mathcal{J}}_{\perp}^{i}
    (\bm{b}_{\perp},P^{+};\lambda^{\prime},\lambda) 
&:= \int dY^{-}\,
    \epsilon_{\perp}^{ij}
    \langle 
    J_{5}^{+-j}
    (\bar{\bm{Y}}) 
    \rangle_{\bar{\bm{0}},\bar{\bm{P}}}^{\lambda^{\prime}\lambda} \notag\\
& = \int dY^{-}\,
    \biggl[
    \tilde{\mathcal{L}}_{\perp}^{i}
    (\bar{\bm{Y}},P^{+};\lambda^{\prime},\lambda) 
  + \tilde{\mathcal{S}}_{\perp}^{i}
    (\bar{\bm{Y}},P^{+};\lambda^{\prime},\lambda) 
    \biggr],  
\label{def:LF_spatial_distribution}
\end{align}
where $\bm{b}_{\perp}:=\bm{x}_{\perp}-\bm{\mathcal{R}}_{n,\perp}$ 
denotes the transverse position relative to the center of \ac{LF} momentum,
which is distinguished from that of the \ac{IF} formalism.
We express the longitudinal \ac{LF} chiral \ac{OAM} and chiral intrinsic spin distributions as
\begin{align}
    \tilde{\mathcal{L}}^{+}
    (\bar{\bm{Y}},P^{+};\lambda^{\prime},\lambda)
& = \epsilon_{\perp}^{ij}
    \mathcal{R}_{n,\perp}^{i}
    \langle    T_{5}^{+j}(\bar{\bm{Y}})    \rangle_{\bar{\bm{0}},\bar{\bm{P}}}^{\lambda^{\prime}\lambda}
  + \epsilon_{\perp}^{ij}
    \int \frac{d\Delta^{+}d^{2}\Delta_{\perp}}{(2\pi)^{3}}\,
    e^{i\bm{\bar{\Delta}}\cdot\bm{\bar{Y}}}
    \Bigl(
  - i \frac{\partial}
    {\partial \Delta_{\perp}^{i}}
    \langle\langle T_{5}^{+j}\rangle\rangle_{n}
    \Bigr), \notag\\
    \tilde{\mathcal{S}}^{+}
    (\bar{\bm{Y}},P^{+};\lambda^{\prime},\lambda)
& = \frac{1}{2}
    \int \frac{d\Delta^{+}d^{2}\Delta_{\perp}}{(2\pi)^{3}}\,
    e^{i\bm{\bar{\Delta}}\cdot\bm{\bar{Y}}}
    \langle\langle \bar{\psi}\gamma^{+}\psi\rangle\rangle_{n}.
\label{def:LF_longitudinal_OAM_spin}
\end{align}
Similarly, the transverse \ac{LF} chiral \ac{OAM} and chiral intrinsic spin distributions are given by
\begin{align}
    \tilde{\mathcal{L}}_{\perp}^{i}
    (\bm{\bar{Y}},P^{+};\lambda^{\prime},\lambda)
& = \epsilon_{\phantom{i-}\alpha\beta}^{i-}
    \mathcal{R}_{n}^{\alpha}
    \langle    T_{5}^{+\beta}(\bar{\bm{Y}})    \rangle_{\bar{\bm{0}},\bar{\bm{P}}}^{\lambda^{\prime}\lambda}
  + \epsilon_{\phantom{i-}\alpha\beta}^{i-}
    \int \frac{d\Delta^{+}d^{2}\Delta_{\perp}}{(2\pi)^{3}}\,
    e^{i\bm{\bar{\Delta}}\cdot\bm{\bar{Y}}}
    \Bigl(
    i \frac{\partial}
    {\partial \Delta_{\alpha}}
    \langle\langle T_{5}^{+\beta}\rangle\rangle_{n}
    \Bigr), \notag\\
    \tilde{\mathcal{S}}_{\perp}^{i}
    (\bm{\bar{Y}},P^{+};\lambda^{\prime},\lambda)
& = \frac{1}{2}
    \int \frac{d\Delta^{+}d^{2}\Delta_{\perp}}{(2\pi)^{3}}\,
    e^{i\bm{\bar{\Delta}}\cdot\bm{\bar{Y}}}
    \langle\langle \bar{\psi}\gamma^{i}\psi\rangle\rangle_{n}.
    \label{def:LF_transverse_OAM_spin}
\end{align}
On the right-hand sides, 
we evaluate the normalized matrix elements of $T_{5}^{+\mu}$ in the \ac{LF} \ac{GF}, 
characterized by the \ac{LF} momentum transfer 
$\Delta^{\mu} = (\Delta^{+},\Delta^{-},\bm{\Delta}_{\perp})$ and 
\ac{LF} average momentum $P^{\mu} = (P^{+},P^{-},\bm{0}_{\perp})$.
As in the \ac{IF} \ac{GF}, 
the \ac{LF} energy transfer $\Delta^{-}$ generally 
remains nonzero even for on-shell states~\cite{Lorce:2026gud}.
As in the preceding analysis,
we choose the center of \ac{LF} momentum
as the origin of the \ac{LF} coordinate system,
so that $\bar{\bm{\mathcal{R}}}_{n}=\bar{\bm{0}}$.
Consequently, the explicit center-dependent terms
in Eqs.~\eqref{def:LF_longitudinal_OAM_spin}
and \eqref{def:LF_transverse_OAM_spin} vanish.

\subsubsection{Longitudinal light-front components}
\label{sec:341}

As in the \ac{IF} formalism (see Eq.~\eqref{chiral_longitudinal_TAM_multipole}),
the longitudinal \ac{LF} chiral \ac{TAM} distribution in the transverse plane
consists of a spin-independent monopole and a spin-dependent dipole,
\begin{align}
    \tilde{\mathcal{J}}^{+}
    (\bm{b}_{\perp};\lambda^{\prime},\lambda)
& = \delta_{\lambda^{\prime}\lambda}
    \tilde{\mathcal{J}}_{0}^{L}(b)
  + \epsilon_{\perp}^{ij}
    \sigma_{\lambda^{\prime}\lambda}^{i}
    \mathcal{X}_{1}^{j}(\phi_{\bm{b}})
    \tilde{\mathcal{J}}_{1}^{L}(b),
\label{LF_chiral_longitudinal_TAM_multipole}
\end{align}
and the same decomposition holds for $\tilde{\mathcal{L}}^{+}    (\bm{b}_{\perp};\lambda^{\prime},\lambda)$ 
and $\tilde{\mathcal{S}}^{+}    (\bm{b}_{\perp};\lambda^{\prime},\lambda)$.
All three distributions are independent of $P^{+}$
because of the kinematical nature of longitudinal \ac{LF} boosts.

The corresponding radial profiles are given by
\begin{align}
    \tilde{\mathcal{J}}_{0}^{L}(b)
& = \int
    \frac{d^{2}\Delta_{\perp}}{(2\pi)^{2}}  \,
    e^{-i\bm{\Delta}_{\perp}\cdot\bm{b}_{\perp}}
    \tilde{\mathcal{J}}_{0}^{L}(t), \notag\\
    \tilde{\mathcal{J}}_{1}^{L}(b)
& = - \frac{1}{2M_{N}}
    \frac{d}{db}
    \int
    \frac{d^{2}\Delta_{\perp}}{(2\pi)^{2}}  \,
    e^{-i\bm{\Delta}_{\perp}\cdot\bm{b}_{\perp}}
    \tilde{\mathcal{J}}_{1}^{L}(t).
\end{align}
Writing $\tilde{\mathcal{J}}_{n}^{L}(t)
=\tilde{\mathcal{L}}_{n}^{L}(t)+\tilde{\mathcal{S}}_{n}^{L}(t)$
for $n=0,1$, we obtain the monopole amplitudes
\begin{align}
    \tilde{\mathcal{L}}_{0}^{L}
    (t)
& = \frac{d}{dt}
    \Bigl\{
    \frac{t}{2}
    \bigl[
    \tilde{A}(t)
  + \tilde{C}(t)
    \bigr]
    \Bigr\},
&   \tilde{\mathcal{S}}_{0}^{L}
    (t)
& = \frac{1}{2}
    F_{1}(t),
\label{LF_monopole}
\end{align}
and the dipole amplitudes
\begin{align}
    \tilde{\mathcal{L}}_{1}^{L}
    (t)
& = \frac{1}{4}
    \bigl[
    \tilde{B}(t)
  + \tilde{D}(t)
    \bigr]
  - 4M_{N}^{2}
    \frac{d}{dt}
    \Bigl\{
    \frac{1}{2}
    \bigl[
    \tilde{A}(t)
  + \tilde{C}(t)
    \bigr]
  - \tilde{F}(t)
    \Bigr\},
&   \tilde{\mathcal{S}}_{1}^{L}
    (t)
& = \frac{1}{2}
    F_{2}(t).
\label{LF_dipole}
\end{align}
These amplitudes coincide with those of the \ac{IMF} in the \ac{IF} formalism given in Eq.~\eqref{IF_longitudinal_IMF}
\begin{align}
    \tilde{\mathcal{L}}_{n}^{L}(t)
& = \tilde{L}_{n}^{L}(t,\infty),
&   \tilde{\mathcal{S}}_{n}^{L}(t)
& = \tilde{S}_{n}^{L}(t,\infty),
&   n&=0,1.
\end{align}
The last column of Figure~\ref{fig:longitudinal} therefore also
represents the \ac{LF} distributions for a transversely polarized nucleon.

Due to the similar multipole structure,
integration over the transverse plane leaves only the forward monopole amplitudes, yielding
\begin{align}
    \tilde{\mathcal{J}}^{+}
    (\lambda^{\prime},\lambda)
& := \int d^{2}b_{\perp}\,
    \tilde{\mathcal{J}}^{+}
    (\bm{b}_{\perp};\lambda^{\prime},\lambda)
  = \tilde{\mathcal{L}}^{+}
    (\lambda^{\prime},\lambda)
  + \tilde{\mathcal{S}}^{+}
    (\lambda^{\prime},\lambda),
\end{align}
with the corresponding orbital and spin contributions
\begin{align}
    \tilde{\mathcal{L}}^{+}
    (\lambda^{\prime},\lambda)
& = \frac{1}{2}
    \delta_{\lambda^{\prime}\lambda}
    \bigl[
    \tilde{A}(0)
  + \tilde{C}(0)
    \bigr], 
&   \tilde{\mathcal{S}}^{+}
    (\lambda^{\prime},\lambda)
& = \frac{1}{2}
    \delta_{\lambda^{\prime}\lambda}
    F_{1}(0).
\label{LF_longitudinal_sum_rules}
\end{align}
These moments are independent of not only the longitudinal momentum $P^{+}$, 
but also the nucleon polarization.
Since the gluon contribution vanishes, 
the moments of the longitudinal \ac{LF} chiral \ac{OAM}, intrinsic spin, 
and \ac{TAM} reproduce the quark spin-orbit, spin-spin, and spin-\ac{TAM} sum rules, 
respectively~\cite{Lorce:2014mxa}.

\subsubsection{Transverse light-front components}
\label{sec:342}

The transverse \ac{LF} chiral \ac{AM} distributions share the same dipole structure as those of the \ac{IF} formalism in Eq.~\eqref{chiral_transverse_TAM_multipole},
\begin{align}
    \tilde{\mathcal{J}}_{\perp}^{i}
    (\bm{b}_{\perp},P^{+};\lambda^{\prime},\lambda)
& = - \sigma_{\lambda^{\prime}\lambda}^{3}
    \epsilon_{\perp}^{ij}
    \mathcal{X}_{1}^{j}(\phi_{\bm{b}})
    \tilde{\mathcal{J}}_{1}^{T}(b,P^{+}),
\label{multipole_LF_transverse}
\end{align}
where the same multipole decomposition applies 
to the transverse \ac{LF} chiral \ac{OAM}
and chiral intrinsic spin distributions.
The corresponding radial profile
\begin{align}
    \tilde{\mathcal{J}}_{1}^{T}(b,P^{+})
& = - \frac{1}{2M_{N}}
    \frac{d}{db}
    \int
    \frac{d^{2}\Delta_{\perp}}{(2\pi)^{2}}\,
    e^{-i\bm{\Delta}_{\perp}\cdot\bm{b}_{\perp}}
    \tilde{\mathcal{J}}_{1}^{T}(t,P^{+})
\label{def:LF_transverse_chiral_TAM_multipole_radial_profile}
\end{align}
has the same structure as in Eq.~\eqref{def:transverse_chiral_TAM_multipole_radial_profile}.
Unlike their longitudinal counterparts, 
the transverse distributions depend explicitly on 
$P^{+}$ through an overall kinematical factor $M_{N}/P^{+}$.

The orbital and intrinsic spin contributions to the dipole amplitude
$\tilde{\mathcal{J}}_{1}^{T}(t,P^{+})
=\tilde{\mathcal{L}}_{1}^{T}(t,P^{+})+\tilde{\mathcal{S}}_{1}^{T}(t,P^{+})$
are given by
\begin{align}
    \frac{P^{+}}{M_{N}}
    \tilde{\mathcal{L}}_{1}^{T}(t,P^{+})
& = \sqrt{1+\tau}
    \sin^{2}{\frac{\theta_{M}}{2}}
    \frac{1}{\tau}
    \bigl[
    \tilde{J}_{0}(t)
  - \tilde{S}_{0}(t)
    \bigr]
  - \frac{\sqrt{1+\tau}}{2}
    \cos^{2}{\frac{\theta_{M}}{2}}
    \bigl[
    \tilde{J}_{2}(t)
  - \tilde{S}_{2}(t)
    \bigr]
    \notag\\
& + 4M_{N}^{2}
    \frac{d}{dt}
    \Bigl\{
    \sqrt{1+\tau}
    \Bigl[
    \tilde{S}_{0}(t)
  - \frac{\tau}{2}
    \tilde{S}_{2}(t)
    \Bigr]
    \Bigr\}, \notag\\
    \frac{P^{+}}{M_{N}}
    \tilde{\mathcal{S}}_{1}^{T}(t,P^{+})
& = \frac{1}{2}
    G_{M}(t),
\label{LF_transerse}
\end{align}
where $\theta_M$ denotes the Melosh rotation angle
(see Appendix~\ref{appendix:wigner_rotation_angles}).
Both rescaled amplitudes are invariant under longitudinal \ac{LF} boosts.
Combining the intrinsic spin terms 
in Eqs.~\eqref{IF_transerse_IMF} and \eqref{LF_transerse}, 
we obtain the following matching relation 
for the transverse chiral intrinsic spin amplitudes
\begin{align}
    \frac{P^{+}}{M_{N}}
    \tilde{\mathcal{S}}_{1}^{T}(t,P^{+})
  = \lim_{P^{3}\to\infty}
    \gamma_{P}
    \tilde{S}_{1}^{T}(t,P^{3})
  = \frac{1}{2}
    G_{M}(t).
\end{align}
Because transverse \ac{LF} rotations are dynamical, 
matching the transverse chiral \ac{OAM} distributions 
also requires the parity-odd partner 
of the transverse \ac{IF} boost generator, $K_{5}^{i}$. 
We define this operator as the negative dipole moment of the chiral energy density.
Its spatial distribution shares the dipole structure of Eq.~\eqref{multipole_LF_transverse},
apart from the absence of the transverse Levi-Civita tensor $\epsilon_{\perp}^{ij}$.
The corresponding dipole amplitude is given by
\begin{align}
    \tilde{K}_{1}^{T}(t,P^{3})
& = 4M_{N}P^{3}
    \frac{d}{dt}
    \tilde{A}(t).
\end{align}
In analogy with Eq.~(90) of Ref.~\cite{Lorce:2026gud}, 
we obtain the following matching relation
\begin{align}
    \frac{P^{+}}{M_{N}}
    \tilde{\mathcal{L}}_{\perp}^{i}
    (\bm{b}_{\perp},P^{+};\lambda^{\prime},\lambda)
& = \lim_{P^{3}\to\infty}
    \gamma_{P}
    \Bigl[
    \tilde{L}_{\perp}^{i}
    (\bm{b}_{\perp},P^{3};s^{\prime},s)
  + \epsilon_{\perp}^{ij}
    \tilde{K}_{\perp}^{j}
    (\bm{b}_{\perp},P^{3};s^{\prime},s)
    \Bigr].
    \label{LF_IF_transverse_chiral_OAM_matching}
\end{align}
The distinction between canonical spin
and \ac{LF} helicity polarizations disappears in the \ac{IMF}.
The leading $\mathcal{O}(P^{3})$ contributions
inside the brackets cancel exactly,
leaving an $\mathcal{O}[(P^{3})^{-1}]$ term that,
upon rescaling, reproduces the \ac{LF} distribution.
This provides a nontrivial consistency check
of our independent derivations in the two formalisms.

Finally, the purely dipolar structure implies 
that both the transverse \ac{LF} chiral \ac{OAM} 
and transverse \ac{LF} chiral intrinsic spin contributions 
vanish upon integration over the transverse plane,
\begin{align}
    \tilde{\mathcal{L}}_{\perp}^{i}
    (\lambda^{\prime},\lambda)
& := \int d^{2}b_{\perp}\,
    \tilde{\mathcal{L}}_{\perp}^{i}
    (\bm{b}_{\perp},P^{+};\lambda^{\prime},\lambda)
  = 0, \notag\\
    \tilde{\mathcal{S}}_{\perp}^{i}
    (\lambda^{\prime},\lambda)
& := \int d^{2}b_{\perp}\,
    \tilde{\mathcal{S}}_{\perp}^{i}
    (\bm{b}_{\perp},P^{+};\lambda^{\prime},\lambda)
  = 0, \notag\\
    \tilde{\mathcal{J}}_{\perp}^{i}
    (\lambda^{\prime},\lambda)
& = \tilde{\mathcal{L}}_{\perp}^{i}
    (\lambda^{\prime},\lambda)
  + \tilde{\mathcal{S}}_{\perp}^{i}
    (\lambda^{\prime},\lambda)
  = 0.
\end{align}
Since the gluon \ac{POET} vanishes,
these three sum rules imply no net correlation
between the longitudinal \ac{LF} spin of quarks
and their transverse \ac{LF} \ac{OAM}, intrinsic spin,
and \ac{TAM}, respectively,
despite nonvanishing local correlations.

\section{Summary and conclusions}
\label{sec:4}

In this work, we revisited the chiral structure of \ac{QCD}
and introduced the parity-odd partner of the \ac{GAT}.
We showed that the ordinary \ac{GAT} and its parity-odd partner
correspond to the sum and difference of their right- and left-handed
components, respectively.
In our local gauge-invariant decomposition, 
the gluon chiral intrinsic spin is absent, 
while the gluon chiral orbital contribution 
vanishes due to the Schouten identity. 
The parity-odd \ac{GAT} remains nonconserved even in the chiral limit.
In the \ac{LF} formalism, we extended the interpretation
of longitudinal chiral \ac{OAM} in terms of spin-orbit correlations
to its transverse components and discussed analogous
spin-spin and spin-\ac{TAM} correlations.

Using the quantum phase-space formalism,
we investigated the relativistic spatial distributions
of chiral \ac{OAM}, chiral intrinsic spin, and chiral \ac{TAM}
in the transverse plane of polarized nucleons.
In the \ac{BF}, 
the longitudinal and transverse components 
exhibit purely dipolar structures with identical radial profiles 
but different polarization-dependent angular factors.
Longitudinal Lorentz boosts induce a spin-independent monopole
in the longitudinal components,
whereas the transverse components remain purely dipolar
irrespective of the nucleon momentum.
Consequently, the transverse chiral orbital and chiral spin
contributions vanish separately upon integration
despite their nontrivial spatial distributions.
Finally, we established the connection between
the \ac{IF} and \ac{LF} distributions in the \ac{IMF}.
While the longitudinal distributions coincide directly, 
matching the transverse chiral \ac{OAM} distributions 
requires the additional contribution of the chiral boost operator, 
defined as the negative dipole moment of the chiral energy density.

\begin{acknowledgments}
The author thanks C\'edric Lorc\'e for valuable discussions
on the chiral decomposition of the gluon \ac{FST}.
This work was supported in part by a grant of access
to OpenAI models through the ChatGPT for Academic Researchers program.
The models were used to assist in checking derivations and proofs,
as well as in copyediting the manuscript.
\end{acknowledgments}

\appendix

\section{Wigner rotation angles in the generic frame}
\label{appendix:wigner_rotation_angles}

In the \ac{GF}, 
the Lorentz boost parameters follow from the kinematical relations
\begin{align}
    P^{0}
& = \gamma 
    P_{\mathrm{BF}}^{0},
&   P^{3}
& = \gamma\beta 
    P_{\mathrm{BF}}^{0},
&   \Delta^{0}
& = \gamma\beta
    \Delta_{\mathrm{BF}}^{3},
&   \Delta^{3}
& = \gamma
    \Delta_{\mathrm{BF}}^{3},
\end{align}
satisfying
$\gamma = P^{0}/P_{\mathrm{BF}}^{0}$
and 
$\beta = P^{3}/P^{0}$.
The Wigner rotation angles for the initial and final states
are determined by
\begin{align}
    \cos{\frac{\theta+\theta^{\prime}}{2}}
& = \frac{P^{0}+M_{N}(1+\tau)}
    {\mathcal{N}\sqrt{1+\tau}},
    \notag\\
    \sin{\frac{\theta+\theta^{\prime}}{2}}
& = - 
    \eta_{\perp}
    \frac{P^{3}}
    {\mathcal{N}\sqrt{1+\tau}},
    \notag\\
    \cos{\frac{\theta-\theta^{\prime}}{2}}
& = \frac{\eta_{\parallel}^{2}}
    {\tau}
    \frac{P^{0}+M_{N}(1+\tau)}
    {\mathcal{N}\sqrt{1+\tau}}
  + \frac{\eta_{\perp}^{2}}
    {\tau}
    \frac{P^{0}+M_{N}}
    {\mathcal{N}},
    \notag\\
    \sin{\frac{\theta-\theta^{\prime}}{2}}
& = \frac{\eta_{\perp}\eta_{\parallel}}
    {\tau}
    \biggl[
    \frac{P^{0}+M_{N}(1+\tau)}
    {\mathcal{N}\sqrt{1+\tau}}
  - \frac{P^{0}+M_{N}}
    {\mathcal{N}}
    \biggr],
    \label{eq:Wigner_GF}
\end{align}
where $\mathcal{N}  = \sqrt{(p^{\prime 0}+M_{N})(p^{0}+M_{N})}$
is the spinor normalization factor. 
$\eta_{\perp}=|\bm{\Delta}_{\perp}|/(2M_{N})$ and 
$\eta_{\parallel}=(\Delta^{3}/\gamma)/(2M_{N})$ 
denote the dimensionless transverse and longitudinal momentum transfers, 
respectively, with $\eta_{\perp}^{2}+\eta_{\parallel}^{2}=\tau$.
A longitudinal boost induces a Wigner rotation
only for nonzero transverse \ac{BF} momentum transfer.
In this case, the initial- and final-state Wigner rotation angles
coincide for $\eta_{\parallel}=0$ and differ otherwise.

\begin{figure}[!htbp]
	\centering
	\manuscriptgraphic[width=0.7\textwidth]{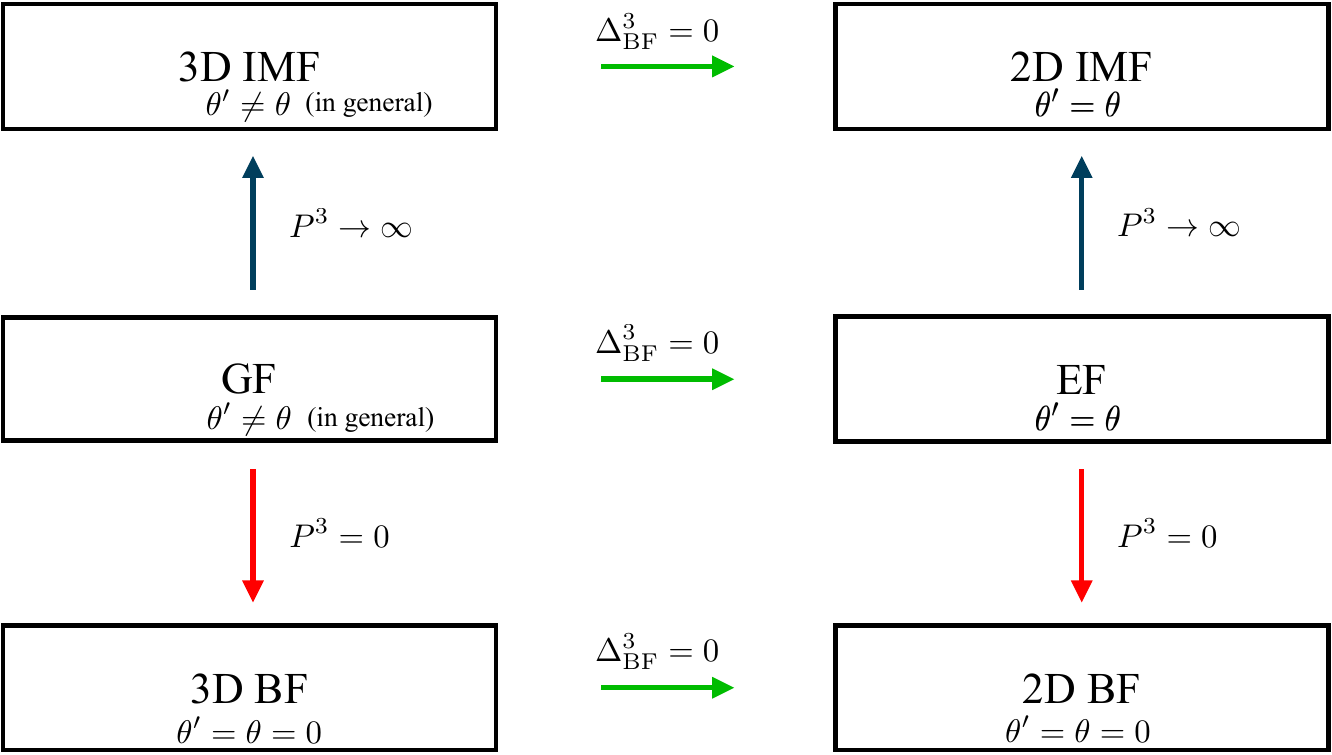}
	\caption{
Kinematical relations between the \ac{GF} and its particular
cases and limits, together with the corresponding relations
between the initial and final Wigner rotation angles.
The green arrows indicate transverse projections
($\Delta_{\mathrm{BF}}^{3}=0$),
while the blue and red arrows indicate the \ac{IMF} ($P^{3}\to\infty$)
and \ac{BF} ($P^{3}=0$) limits, respectively.
}

	\label{fig:family_tree}
\end{figure}

The \ac{GF} encompasses several Lorentz frames of particular
interest, as illustrated in Fig.~\ref{fig:family_tree}.
We discuss the corresponding Wigner rotations in the following
four cases and limits.

\begin{itemize}
\item \textbf{\ac{3D} \ac{BF} limit ($P^{3}=0$).}

In this frame, one has $\gamma=1$, $\beta=0$, and 
$p^{0}\to P_{\mathrm{BF}}^{0}$ and $p^{\prime0}\to P_{\mathrm{BF}}^{0}$.
The Wigner rotation matrices therefore reduce to the identity,
corresponding to\footnote{More generally, 
the rotation angles are defined modulo $2\pi$ in $\mathrm{SO}(3)$
and modulo $4\pi$ in its spin-$1/2$ representation.}
\begin{align}
    \theta=\theta^{\prime}=0.
\end{align}

\item \textbf{\ac{2D} \ac{EF} limit ($\Delta^{3}=0$).}

The transverse projection eliminates the energy transfer,
$\Delta^{0}=0$, so that $p^{0}=p^{\prime0}=P^{0}$.
The two Wigner rotation angles then coincide,
$\theta=\theta^{\prime}$,
and one recovers the Wigner rotation angle in the
\ac{EF}~\cite{Lorce:2020onh,Chen:2022smg,Chen:2023dxp,Won:2025dgc,Won:2026ljg},
\begin{align}
    \cos{\theta}
& = \frac{P^{0}+M_{N}(1+\tau)}{(P^{0}+M_{N})\sqrt{1+\tau}},
&   \sin{\theta}
& = - \frac{\sqrt{\tau}P^{3}}{(P^{0}+M_{N})\sqrt{1+\tau}}.
    \label{eq:Wigner_EF_appendix}
\end{align}

\item \textbf{\ac{3D} \ac{IMF} limit ($P^{3}\to\infty$).}

Taking this limit at fixed momentum transfer in the
\ac{3D} \ac{BF}, one has $\gamma\to\infty$ and $\beta\to 1$.
Since the energies of the initial and final states satisfy
\begin{align}
    \lim_{P^{3}\to\infty}
    \frac{p^{(\prime)0}}{\gamma}
  = P_{\mathrm{BF}}^{0}
    \mp
    \frac{\Delta_{\mathrm{BF}}^{3}}{2},
\end{align}
the corresponding Wigner rotation angles reduce to
\begin{align}
    \lim_{P^{3}\to\infty}\cos{\frac{\theta^{(\prime)}}{2}}
& = \frac{P_{\mathrm{BF}}^{0}+M_{N}\mp\Delta_{\mathrm{BF}}^{3}/2}
    {\sqrt{2(P_{\mathrm{BF}}^{0}+M_{N})
    (P_{\mathrm{BF}}^{0}\mp\Delta_{\mathrm{BF}}^{3}/2)}},
    \notag\\
    \lim_{P^{3}\to\infty}\sin{\frac{\theta^{(\prime)}}{2}}
& = -\frac{|\bm{\Delta}_{\perp}|/2}
    {\sqrt{2(P_{\mathrm{BF}}^{0}+M_{N})
    (P_{\mathrm{BF}}^{0}\mp\Delta_{\mathrm{BF}}^{3}/2)}},
    \label{eq:Wigner_3D_IMF}
\end{align}
where the upper (lower) sign corresponds to the initial
(final) state.
These angles coincide with the corresponding Melosh rotation angles
relating the canonical spin and \ac{LF} helicity states
in the \ac{3D} \ac{BF}, thereby extending the correspondence
established in Ref.~\cite{Chen:2022smg}
to kinematics with nonvanishing longitudinal momentum transfer.

\item \textbf{\ac{2D} \ac{IMF} limit
($P^{3}\to\infty$, $\Delta_{\mathrm{BF}}^{3}=0$).}

When we project the \ac{3D} \ac{IMF} result onto the transverse plane, 
the two Wigner rotation angles coincide and satisfy
\begin{align}
    \cos{\frac{\theta}{2}}
& = \cos{\frac{\theta^{\prime}}{2}}
= \sqrt{\frac{P_{\mathrm{BF}}^{0}+M_{N}}{2P_{\mathrm{BF}}^{0}}},
&   \sin{\frac{\theta}{2}}
& = \sin{\frac{\theta^{\prime}}{2}}
= - \sqrt{\frac{P_{\mathrm{BF}}^{0}-M_{N}}{2P_{\mathrm{BF}}^{0}}}.
    \label{eq:Wigner_2D_IMF}
\end{align}
This reproduces the correspondence between the IMF Wigner rotation
and the Melosh rotation in the \ac{2D} \ac{BF}
established in Ref.~\cite{Chen:2022smg}.

\end{itemize}

\bibliography{POET}

\end{document}